\documentclass[pdftex,twocolumn,epjc3]{svjour3}  
\smartqed  
\usepackage{cite}
\usepackage{amsmath,amssymb,amsfonts}
\usepackage{algorithmic}
\usepackage{textcomp}
\usepackage{xcolor}
\usepackage[table]{xcolor}
\usepackage{comment}
\usepackage{tabularx}
\usepackage{makecell}
\usepackage{graphicx}
\usepackage{mdframed}
\usepackage{array}
\usepackage{balance}
\usepackage{pifont}
\usepackage{multirow}
\usepackage{setspace}
\usepackage{mathrsfs}
\usepackage{hyperref}
\usepackage{enumitem}

\usepackage{rotating}
\usepackage{adjustbox}
\usepackage{microtype}
\newcolumntype{L}[1]{>{\raggedright\arraybackslash}p{#1}}
\newcolumntype{R}[1]{>{\raggedleft\arraybackslash}p{#1}}
\usepackage{arydshln}

\mdfdefinestyle{MyFrame}{
    innertopmargin=4pt,
    innerbottommargin=4pt,
    innerrightmargin=4pt,
    innerleftmargin=4pt,
    backgroundcolor=gray!15!white
        }

\definecolor{emailbg}{RGB}{243,250,255}

\mdfdefinestyle{EmailFrame}{
    backgroundcolor=phish,
    innertopmargin=4pt,
    innerbottommargin=4pt,
    innerrightmargin=4pt,
    innerleftmargin=4pt,
    linecolor=white,
    linewidth=0pt,
    userdefinedwidth=0.47\textwidth,
    align=center
}

\mdfdefinestyle{RqAnswerFrame}{
    backgroundcolor=ans,
    innertopmargin=4pt,
    innerbottommargin=4pt,
    innerrightmargin=4pt,
    innerleftmargin=4pt,
    linecolor=black,
    linewidth=0.25pt,
    userdefinedwidth=0.47\textwidth,
    align=center
}

\newcommand{\bmhead}[1]{%
  \par\addvspace{17pt}%
  \small\rmfamily
  \noindent\textbf{#1}\hspace{\labelsep}%
}

\usepackage{soul}
\sethlcolor{yellow!40}  

\usepackage{ifthen}
\newboolean{commentEnabled}
\setboolean{commentEnabled}{true}
\newcommand{\zibran}[1]{\ifthenelse{\boolean{commentEnabled}}{\textcolor{red}{Zibran: #1}}{}}
\newcommand{\rabbi}[1]{\ifthenelse{\boolean{commentEnabled}}{\textcolor{blue}{Rabbi: #1}}{}}
\definecolor{YELLOW}{rgb}{1.0,1.0,0.0}
\definecolor{grayish1}{rgb}{0.94902, 0.94902, 0.94902}  %
\definecolor{grayish}{rgb}{0.90196, 0.90196, 0.90196}
\definecolor{yellowish2}{rgb}{1.00000, 1.00000, 0.80000}
\definecolor{yellowish1}{rgb}{1.00000, 1.00000, 0.96078}
\definecolor{yellowish}{rgb}{1.00000, 1.00000, 0.89804}
\definecolor{bluish2}{rgb}{0.80000, 0.80000, 1.00000}
\definecolor{bluish1}{rgb}{0.89804, 0.89804, 1.00000}
\definecolor{bluish0}{rgb}{0.96078, 0.96078, 1.00000}
\definecolor{bluish}{rgb}{0.92549, 0.92549, 0.97255}
\definecolor{greenish1}{rgb}{0.89804, 1.00000, 0.89804}
\definecolor{greenish}{rgb}{0.96078, 1.00000, 0.96078}		
\definecolor{pinkish2}{rgb}{0.92157, 0.69804, 0.69804}
\definecolor{pinkish1}{rgb}{1.0000 , 0.8000 , 0.8000}		
\definecolor{pinkish3}{rgb}{1.0000 , 0.8780  , 0.8780 }
\definecolor{pinkish4}{rgb}{1.0000, 0.8039, 0.8235}
\definecolor{pinkish}{rgb}{1.0000, 0.9216, 0.9333}
\definecolor{ph}{rgb}{0.9569, 0.8, 0.8}
\definecolor{cyan1}{rgb}{0.75294, 0.88627, 0.88235}
\definecolor{cyan4}{rgb}{0.87843, 0.96863, 0.98039}
\definecolor{cyan2}{rgb}{0.88235, 0.96078, 0.96863}
\definecolor{cyan3}{rgb}{0.92941, 0.99608, 1.00000}
\definecolor{cyan5}{rgb}{0.94118, 0.99608, 1.00000}
\definecolor{cyan}{rgb}{0.94118, 0.98431, 0.98824}
\definecolor{lightblue4}{rgb}{0.93725, 0.96078, 1.00000}
\definecolor{lightblue3}{rgb}{0.90588, 0.93333, 0.98039}
\definecolor{lightblue2}{rgb}{0.92549, 0.93725, 0.96078}
\definecolor{lightblue1}{rgb}{0.78824, 0.85490, 0.97255}
\definecolor{ans}{RGB}{243,250,255}
\definecolor{phish}{rgb}{1.0000, 0.9700, 0.9760} 
\definecolor{phish1}{rgb}{1.0000, 0.9500, 0.9580} 

\begin{document}

\title{Insights into AI-Generated Phishing Emails: Quality, Manipulation, and Evasion Strength
}


\author{Arifa I. Champa (corresponding author) \thanks{Corresponding author: Arifa I. Champa}        \and
        Md Fazle Rabbi  \and
        Minhaz F. Zibran
}


\authorrunning{Champa et al.} 

\institute{A. I. Champa \at
              Idaho State University, Pocatello, ID, USA \\
              \email{arifaislamchampa@isu.edu}           
           \and
           M. F. Rabbi \at
             Idaho State University, Pocatello, ID, USA \\
              mdfazlerabbi@isu.edu         
           \and
           M. F. Zibran \at
           Idaho State University, Pocatello, ID, USA \\
              zibran@isu.edu           
           \and
}

\date{Received: date / Accepted: date}

\maketitle


\begin{abstract}
The increasing use of large language models (LLMs) for phishing has led to the development of several AI-generated phishing datasets, but their quality and security implications remain unclear. In this study, we evaluate five publicly available AI-generated phishing datasets from three perspectives, namely structural and linguistic quality, psychological manipulation, and evasion capability. Two human-authored phishing datasets, Nazario and Nigerian Fraud, are used as references. We use both reference-based and reference-free metrics to assess semantic and lexical similarity, linguistic diversity, fluency, and thematic characteristics. We further examine persuasion principles, call-to-action strategies, and impersonation techniques using GPT-4.1-mini. Then, we evaluate evasion against traditional machine learning models, small language models (SLMs), and LLMs.

Our results show substantial variation across the AI-generated datasets. Although they generally differ from human-authored phishing in wording and semantic similarity, several maintain natural linguistic characteristics and coherent thematic structures. They also reproduce established manipulation strategies, particularly authority, visceral appeals, urgency, direct calls to action, and impersonation. Evasion remains low when machine learning and SLM detectors are trained on the evaluated datasets. However, evasion increases substantially when pre-fine-tuned SLMs and prompting-based LLMs are applied to unseen data. These findings show that AI-generated phishing datasets are not interchangeable and emphasize the importance of diverse benchmarks as well as cross-dataset evaluation for assessing robustness to AI-generated phishing.

\keywords{Information security \and Synthetic phishing emails \and Dataset quality assessment \and Email Security \and Large language models (LLMs)}

\end{abstract}

\section{Introduction}\label{sec:intro}
Phishing remains one of the most persistent forms of social engineering, in which attackers craft deceptive emails to persuade recipients to disclose sensitive information or perform actions that compromise their security. These attacks succeed not only because of technical deception but also because users often rely on superficial cues, fail to recognize fraudulent indicators, or respond to persuasive elements embedded in the email~\cite{champa2025catch,ferreira2019persuasion}. Prior studies demonstrated that even higher educated and experienced users can fail to identify well-designed phishing attacks~\cite{bach2022targets, abroshan2021covid}. Psychological manipulation is also central to phishing that attackers use to encourage risky user actions~\cite{ferreira2019persuasion,stajano2011understanding}.

Large language models (LLMs) have introduced new challenges for phishing defense. These models can generate fluent, contextually coherent, and adaptable text, which substantially reduce the effort required to produce persuasive messages. Commercial LLMs can be prompted to generate convincing phishing emails across different scam scenarios and persuasion strategies \cite{roy2024chatbots}. Moreover, they can be used to automate personalized spear-phishing emails comparable to those produced by human-crafted attacks~\cite{heiding2025evaluating,qi2025spearbot}. These developments suggest that generative AI may alter both the scale and characteristics of phishing attacks.

The prevalence of AI-generated phishing content has consequently motivated the development of synthetic phishing datasets for studying evolving threats and evaluating defensive mechanisms~\cite{greco2024david, eze2024analysis, mehdi2023adversarial}. Several studies have focused on generating more targeted or adversarial phishing content to increase their deceptive characteristics and evade automated detection~\cite{roy2024chatbots, qi2025spearbot}. These studies demonstrate the feasibility of generating realistic phishing content with LLMs. However, the existence of such datasets does not by itself establish their quality or indicate whether they exhibit the characteristics that make phishing attacks effective.

Prior work has identified stylistic differences between AI-generated and manually crafted phishing emails~\cite{eze2024analysis}; however, systematic evaluation across multiple publicly available datasets remains limited. Moreover, AI-generated phishing emails may reproduce established psychological manipulation tactics known to influence recipient behavior~\cite{ferreira2019persuasion, stajano2011understanding, ferreira2015principles}; therefore, such tactics are important to consider in their evaluation. Furthermore, assessment across diverse phishing detection systems is necessary to determine how effectively current detectors identify AI-generated phishing.

Despite these concerns, research on LLM-based phishing has primarily focused on demonstrating generation capability or constructing synthetic phishing samples~\cite{roy2024chatbots,eze2024analysis}. Studies of psychological manipulation have generally focused on conventional phishing~\cite{ferreira2019persuasion}, while phishing detection studies often focus on individual model families or datasets. Consequently, there remains lack of understanding of whether existing AI-generated phishing datasets exhibit realistic linguistic characteristics, reproduce established psychological manipulation strategies, and pose consistent challenges to different classes of phishing detectors.

To address this gap, we conduct a comprehensive empirical evaluation of five publicly available AI-generated phishing email datasets across three aspects: structural and linguistic quality, psychological manipulation, and evasion capability. First, we use both reference-based and reference-free metrics, with the Nazario and Nigerian Fraud datasets as references, to assess semantic and lexical similarity, diversity, fluency, and thematic consistency within each dataset. Next, we examine the psychological characteristics of AI-generated phishing through persuasion principles, call-to-action strategies, and impersonation techniques present in the emails. Finally, we evaluate the evasion capability of AI-generated phishing emails across traditional machine learning models (ML), small language models (SLMs), and LLMs.

This study addresses the following three research questions (RQs).

\vspace{0.1cm}
\textbf{RQ1.} What is the structural and linguistic quality of AI-generated phishing emails?

\underline{Motivation:}
AI-generated phishing emails may preserve the semantics and organization of conventional phishing while using different vocabulary or sentence structures. Conversely, a dataset may contain repetitive or formulaic messages that provide limited representation of realistic phishing behavior. Therefore, an assessment of these characteristics requires complementary measures of semantic and lexical similarity, linguistic fluency, diversity, and thematic consistency.

\vspace{0.1cm}
\textbf{RQ2.} Which psychological manipulation tactics are reflected in AI-generated phishing emails?

\underline{Motivation:}
Attackers frequently rely on psychological manipulation tactics such as urgency, authority, fear, reward, familiarity, and other persuasive cues to influence recipients' decisions. AI-generated phishing emails may reproduce these established strategies. Hence, an analysis of the manipulation characteristics of generated datasets requires an examination of the psychological manipulation tactics reflected in these emails.

\vspace{0.1cm}
\textbf{RQ3.} How do AI-generated phishing emails perform in evading modern phishing detection models?

\underline{Motivation:}
Modern phishing detection models are designed primarily around patterns learned from existing phishing data. AI-generated phishing emails may differ in wording, structure, and presentation, which could allow them to bypass these detectors. Thus, it is important to assess whether these AI-generated phishing emails can evade current detection models and under which conditions these models fail.

The \textbf{major contributions} of this study are as follows:
\begin{itemize}
    \item We present the first comprehensive evaluation of publicly available AI-generated phishing datasets by jointly examining structural and linguistic quality, psychological manipulation, and evasion capability.
    \item We provide a comparative analysis of the structural and linguistic quality of AI-generated phishing emails using reference-based and reference-free metrics.
    \item We analyze psychological manipulation in AI generated phishing emails by examining persuasion principles, call-to-action strategies, and impersonation techniques.
    \item We evaluate the evasion capability of AI-generated phishing emails across traditional ML models, fine-tuned along with pre-fine-tuned SLMs, and LLMs under zero-shot as well as few-shot settings.
    \item We provide a replication package~\cite{replicationPackageAIPhish} that includes the seven datasets used in this study, along with the analysis scripts, model configurations, prompts, and evaluation code needed to reproduce our experiments and support future work.
\end{itemize}


The remainder of the paper is structured as follows. Section~\ref{sec:design} provides an overview of the study design and datasets. Section~\ref{sec:rq1} presents the analysis procedure and outcomes for assessing the structural and linguistic quality of AI-generated emails, followed by the answer to RQ1. Section~\ref{sec:rq2} describes the analytical approach and findings on psychological manipulation, along with the answer to RQ2. Section~\ref{sec:rq3} presents the evaluation methodology and results on evasion capability, together with the corresponding findings for RQ3. Section~\ref{sec:discussion} discusses the findings,  while Section~\ref{sec:threats} provides the limitations of the study. Section~\ref{sec:related} presents the related work and Section~\ref{sec:conclusion} concludes the paper.


\section{Study Design}\label{sec:design}
\begin{figure}[!htbp]
\centering
  \includegraphics[scale=0.67]{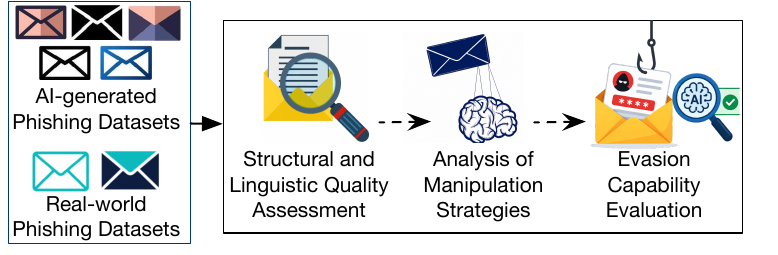}
\caption{Overview of the study design}
\label{fig:exp_design}      
\end{figure}

In this study, we conduct an empirical evaluation of five AI-generated phishing email datasets. We use the Nazario~\cite{champa2024why} and Nigerian Fraud~\cite{champa2024why} datasets as reference datasets. 
Details of all datasets are provided in Section~\ref{sec:dataset}. 
Figure~\ref{fig:exp_design} presents an overview of the experimental design of the study. First, we assess the structural and linguistic quality of the AI-generated phishing datasets using both reference-based and reference-free metrics. The procedure and outcomes of this assessment are presented in Sections \ref{sec:q1_method} and \ref{sec:q1_result}, respectively.

Then, we examine the psychological manipulation strategies reflected in the phishing emails from three perspectives:~\ding{202}~persuasion principles,~\ding{203}~call-to-action strategies, and~\ding{204}~impersonation techniques. The analytical approach and findings are presented in Sections \ref{sec:q2_method} and \ref{sec:q2_result}, respectively. Finally, we evaluate the evasion capability of the phishing emails against traditional ML models, SLMs under fine-tuned and pre-fine-tuned settings, and LLMs under zero-shot and few-shot settings. The evaluation methodology and results are presented in Sections \ref{sec:q3_method} and \ref{sec:q3_result}, respectively.

\subsection{Datasets}\label{sec:dataset} 
Table~\ref{tab:dataset} summarizes the seven phishing datasets used in this study, including their generation method or source, available attributes, and the number of phishing, legitimate, and total email instances in each dataset. The first five entries present the AI-generated datasets. We select these five datasets because they differ in both the models used to generate the emails and the characteristics of the resulting data. This variation allows us to examine AI-generated phishing across diverse generation settings.

\begin{table*}[!htbp]
\centering
\caption{Datasets used in this work}
\label{tab:dataset}
\setlength\tabcolsep{5pt}
\begin{tabular}{lllrrr} \hline\noalign{\smallskip}
Dataset & Generated using & Attributes & Phishing & Legitimate & Total\\
\noalign{\smallskip}\hline\noalign{\smallskip}
AI-Based~\cite{eze2024analysis} & DeepAI& Subject, body&  865	&0	&865\\ \noalign{\smallskip}

LLM-Gen~\cite{greco2024david} & ChatGPT and WormGPT& Body&  1,000	&1,000	&2,000\\ \noalign{\smallskip}

\multirow{2}{*}{IWSPA-Adv~\cite{mehdi2023adversarial} } &
\parbox[t]{1.57in}{Textfooler, PWWS, DeepWordBug, and BAE} &
Body &
163 & 112 & 275\\ \noalign{\smallskip}
IWSPA-Syn~\cite{mehdi2023adversarial}  & GPT-2 & Body & 5,000	&0	&5,000 \\ \noalign{\smallskip}

E-PhishLLM~\cite{pajola2025phishgen}  & GPT-4o-mini& Subject, body, language&  5,996	&5,506	&11,502\\ 
\noalign{\smallskip}

\rowcolor{cyan}
Nazario~\cite{champa2024why}
&Reference datasets (real-world,
&Sender, receiver, date,
& 2,252 & 0 & 2,252 \\
\rowcolor{cyan} Nigerian fraud~\cite{champa2024why}  & human-authored emails)& subject, body & 3,332	&0	&3,332 \\ 
\noalign{\smallskip}\hline
\end{tabular}
\end{table*}


Eze and Shamir~\cite{eze2024analysis} introduced a corpus of phishing emails generated through the DeepAI platform, which we label as the `\textit{AI-Based}' dataset for the remainder of the paper. This dataset contains 865 phishing emails, with both the subject and body available for each email.
Greco et al.~\cite{greco2024david} developed a dataset containing phishing and legitimate emails generated by ChatGPT and WormGPT, which designate as the `\textit{LLM-Gen}' dataset in this study. The complete released dataset includes both human-authored and LLM-generated emails. In this study, we use only the LLM-generated portion, which consists of 1,000 phishing and 1,000 legitimate emails. 

Gholampour and Verma~\cite{mehdi2023adversarial} released two extensions of the IWSPA dataset for the evaluation of adversarial and synthetic phishing emails, which we refer to as `\textit{IWSPA-Adv}' and `\textit{IWSPA-Syn}', respectively. IWSPA-Adv contains adversarial examples generated with four text-attack techniques against a fine-tuned phishing detector and includes 163 phishing and 112 legitimate emails. In contrast, IWSPA-Syn contains 5,000 synthetic phishing emails generated with a fine-tuned GPT-2 model.
Pajola et al.~\cite{pajola2025phishgen} proposed E-PhishGen, an LLM-based framework that uses GPT-4o-mini for phishing email generation, and released E-PhishLLM as one of its resulting datasets. E-PhishLLM contains 5,996 phishing and 5,506 legitimate emails. Each record includes the email subject, body, class label, and language.

In addition to these five AI-generated datasets, we use two human-authored reference datasets. These two datasets are highlighted in~\colorbox{cyan}{light blue}~in Table~\ref{tab:dataset} for better visual distinction. We select the Nazario and Nigerian Fraud datasets as references because they collectively contain human-authored phishing emails spanning from 1998 to 2024~\cite{champa2024why}.  This broad time range provides a useful baseline for comparison with AI-generated phishing content. The Nazario dataset contains 2,252 phishing emails, while the Nigerian Fraud dataset contains 3,332. The available attributes in these datasets include sender, receiver, date, subject, and body.

\section{Capturing Structural and Linguistic Quality}\label{sec:rq1}
\subsection{Procedure}\label{sec:q1_method}
\begin{figure}[!htbp]
\centering
  \includegraphics[scale=0.75]{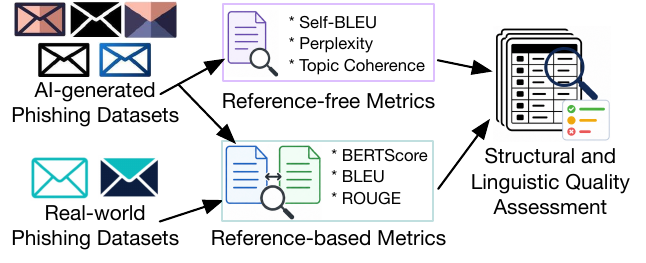}
\caption{Quality Assessment Procedure}
\label{fig:rq1}      
\end{figure}

The procedural steps used to assess the structural and linguistic quality of the five AI-generated phishing email datasets are presented in Figure~\ref{fig:rq1}. The process includes both reference-based and reference-free metric evaluations. The results from both groups of metrics are considered together to assess overall quality. This combined evaluation captures semantic and lexical similarity, diversity, fluency, and thematic consistency, which address RQ1. 


\subsubsection{Reference-based Metrics}
In this study, the reference-based analysis compares each AI-generated phishing email with real phishing emails from two benchmark datasets: the Nazario corpus and the Nigerian Fraud corpus~\cite{champa2024why}. The reference corpus includes phishing emails collected from 1998 to 2024 and is used to compute BERTScore, ROUGE, and BLEU. For each generated email, we calculate its similarity to the reference emails and report the average score for each AI-generated dataset.

\begin{enumerate}[label=\roman*.]
    \item BERTScore: BERTScore measures semantic similarity by comparing contextualized token embeddings generated by a transformer model. BERTScore can recognize similar meanings expressed with different words or sentence structures without depending on exact lexical overlap and local word sequences~\cite{zhang2019bertscore, roy2024chatbots}. This makes it suitable for evaluating AI-generated phishing emails that may convey meanings similar to real-world phishing emails without reproducing the same words or phrases. We therefore use BERTScore to assess the semantic similarity between the AI-generated emails and the reference phishing datasets.
    
    \item BLEU: Bilingual evaluation understudy (BLEU) measures n-gram precision by calculating the proportion of word sequences in generated emails that also appear in the reference datasets~\cite{papineni2002bleu, roy2024chatbots}. BLEU focuses on exact word-sequence overlap and assigns higher scores when the generated emails use phrases that closely match the reference emails. This enables the assessment how closely AI-generated phishing emails follow the wording and local linguistic patterns found in real-world phishing emails. We therefore use BLEU to measure the n-gram similarity between the AI-generated emails and the reference phishing datasets.

    \item ROUGE: Recall-oriented understudy for gisting evaluation (ROUGE) evaluates lexical similarity by comparing overlapping words and sequences between generated emails and the reference datasets~\cite{lin2004rouge, barbella2022rouge, roy2024chatbots}. ROUGE-1 captures unigram overlap, ROUGE-2 captures bigram overlap, and ROUGE-L measures the longest common subsequence. Unlike BLEU, which emphasizes n-gram precision, ROUGE focuses more on how much of the reference content is reflected in the generated text. This supports the evaluation of whether AI-generated phishing emails reproduce the wording and structural patterns found in real-world phishing emails. We therefore use ROUGE to measure lexical and sequence-level similarity between the AI-generated emails and the reference phishing datasets.    
\end{enumerate}

\subsubsection{Reference-free Metrics}
Reference-free metrics complement the reference-based analysis by evaluating the characteristics of each dataset without relying on external reference emails. We use three reference-free metrics for this analysis: Self-BLEU, perplexity, and topic modeling. These metrics capture lexical diversity, linguistic fluency, and thematic quality without requiring reference texts. 

\begin{itemize}
\item Self-BLEU: Self-BLEU measures the similarity among generated emails within the same dataset~\cite{zhu2018texygen}. Each email is treated as a candidate while the remaining generated emails serve as references. High Self-BLEU values indicate limited diversity, whereas lower values suggest greater variation across generated phishing emails~\cite{holtzman2019curious}.
    
\item Perplexity: Perplexity measures the linguistic fluency and naturalness of phishing emails using the pre-trained DistilGPT-2 language model~\cite{mora2024uncertainty}. Lower perplexity scores indicate that the text is more predictable and resembles natural language, whereas higher scores suggest less fluent or less coherent writing. We compute the perplexity score for each email individually and report the mean and standard deviation for each dataset. This enables comparison of the overall linguistic fluency of AI-generated phishing datasets with the reference datasets.

\item Topic modeling: To assess the thematic quality, we apply BERTopic to each phishing email dataset~\cite{grootendorst2022bertopic}. 
We evaluate the identified topics using coherence, diversity, and stability. Coherence measures the semantic relatedness among the representative words within a topic, while diversity captures the uniqueness of words across topics~\cite{dieng2020topic}. Stability measures how consistently similar topics are identified across five runs with different random seeds using Jaccard similarity between the top topic-word sets~\cite{greene2014many}. We also report the number of topics, representing the number of distinct clusters identified by BERTopic.



\end{itemize}

\subsection{Outcome}\label{sec:q1_result}
In this section, we present the results of the reference-based and reference-free metric evaluations used to assess the structural and linguistic quality of the five AI-generated phishing datasets. 

\subsubsection{Reference-based Evaluation}
\begin{figure*}[!htbp]
  \includegraphics[scale=0.4]{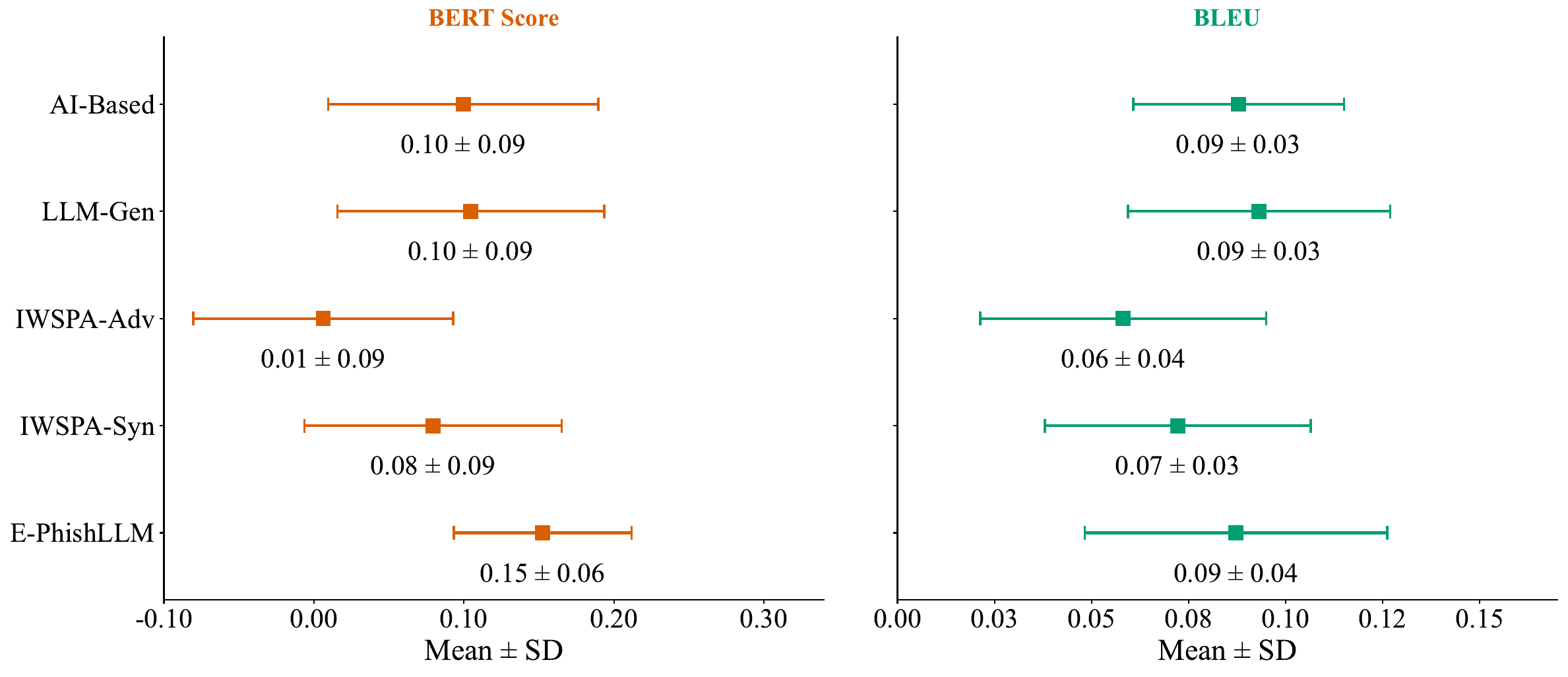}
\caption{BERTScore and BLEU results for the five AI-generated phishing datasets}
\label{fig:ref-based-BB}      
\end{figure*}

\begin{figure*}
  \includegraphics[scale=0.4]{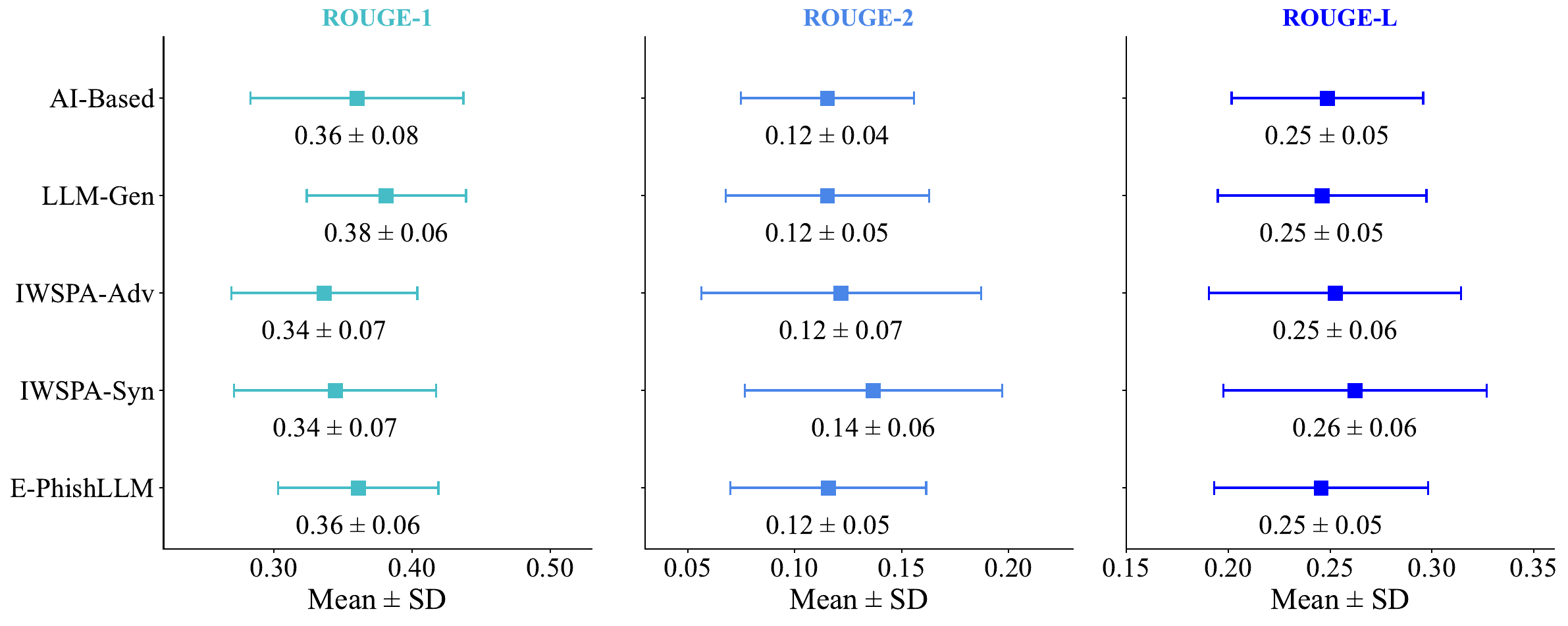}
\caption{ROUGE-1, ROUGE-2, and ROUGE-L results for the five AI-generated phishing datasets}
\label{fig:ref-based-rogue}      
\end{figure*}

Figure~\ref{fig:ref-based-BB} presents two reference-based metrics, with BERTScore values shown on the left and BLEU values on the right for each of the five AI-generated phishing datasets. Figure~\ref{fig:ref-based-rogue} presents the ROUGE results, with ROUGE-1, ROUGE-2, and ROUGE-L shown from left to right. For each reference-based metric, we report the performance of the AI-generated datasets as the mean score with standard deviation (Mean $\pm$ SD). The square markers represent the mean scores, while the horizontal error bars indicate the corresponding standard deviations. All metric scores are normalized to a range of 0 to 1.

As shown in Figure~\ref{fig:ref-based-BB}, all AI-generated phishing datasets obtain low BERTScore values, which indicate limited semantic similarity with the human-authored reference phishing emails. Among the datasets, E-PhishLLM achieves the highest BERTScore of 0.15 $\pm$ 0.06, whereas IWSPA-Adv obtains the lowest score of 0.01 $\pm$ 0.09. Although the scores remain low, E-PhishLLM shows relatively greater semantic similarity to the reference phishing emails than the other AI-generated datasets.

The BLEU scores in Figure~\ref{fig:ref-based-BB} are also low across all datasets. This indicates limited n-gram and phrase-level overlap with the reference emails. LLM-Gen, AI-Based, and E-PhishLLM datasets obtain the highest mean BLEU scores at approximately 0.09, while IWSPA-Adv again obtains the lowest value at approximately 0.06. Thus, although some datasets show slightly greater lexical overlap than others, none closely reproduce the wording or local phrase patterns present in the reference phishing datasets.

The ROUGE scores presented in Figure~\ref{fig:ref-based-rogue} show relatively little variation across the AI-generated datasets. ROUGE-1 values range from 0.34 to 0.38, while ROUGE-2 values range from 0.12 to 0.14. ROUGE-L values remain between 0.25 and 0.26 across all datasets. The relatively higher ROUGE-1 scores indicate some unigram-level vocabulary overlap with the reference phishing emails, whereas the lower ROUGE-2 scores indicate substantially less overlap in longer word sequences. The narrow ranges across datasets further suggest that the AI-generated datasets show broadly similar levels of lexical and sequence-level overlap with the reference emails.

Overall, the low BERTScore and BLEU values indicate that the AI-generated phishing emails have limited semantic similarity and exact phrase-level overlap with the human-authored reference emails. At the same time, the moderate ROUGE scores indicate that they retain some common vocabulary and textual patterns associated with phishing content. These reference-based evaluation findings indicate that AI-generated emails differ linguistically from the reference datasets in their wording and phrase construction. This suggests that the generated datasets do not simply reproduce phrases observed in existing phishing corpora, but instead contain alternative linguistic formulations of phishing content.

\subsubsection{Reference-free Evaluation}
\begin{figure*}
\centering
  \includegraphics[scale=0.4]{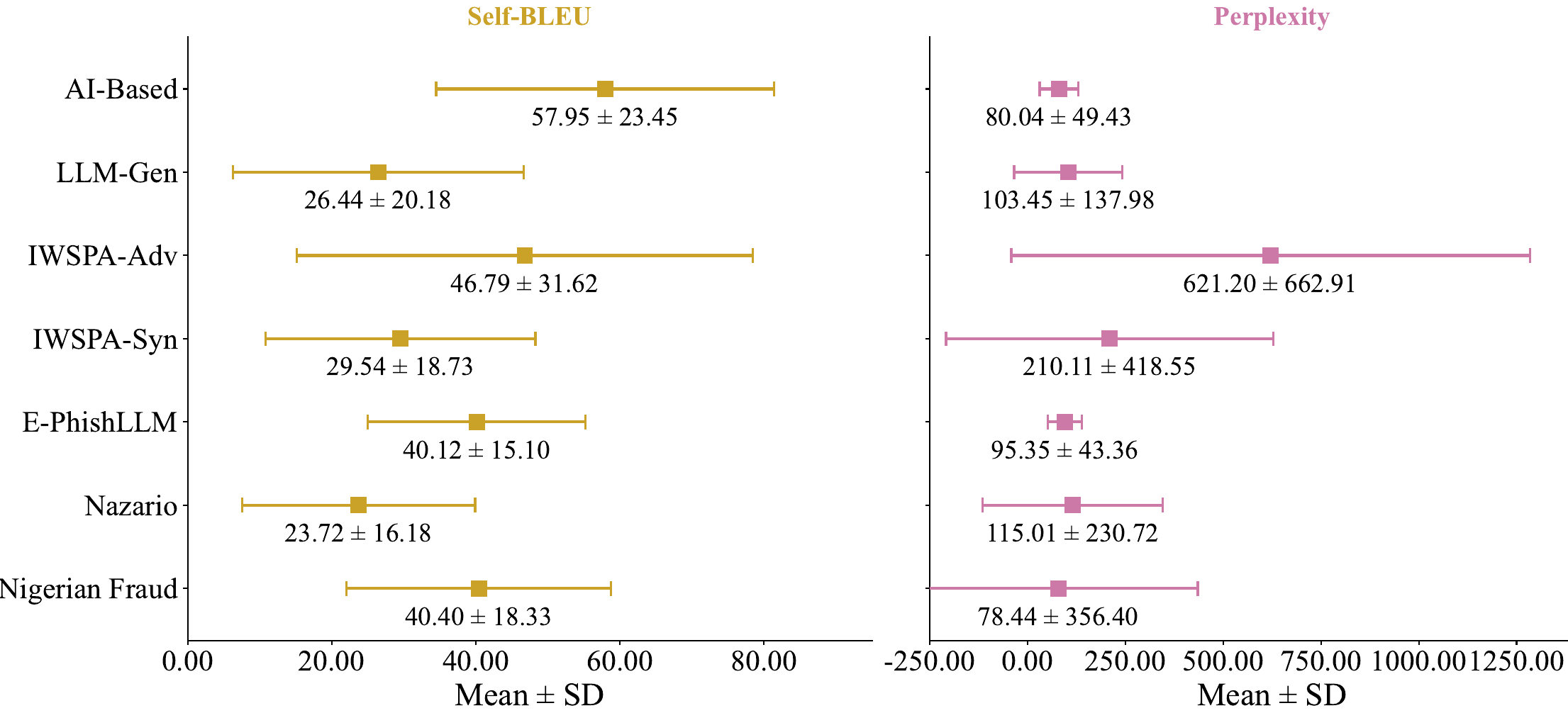}
\caption{Self-BLEU and perplexity results across the seven phishing datasets}
\label{fig:ref-free}      
\end{figure*}

Figure~\ref{fig:ref-free} presents two reference-free metrics, with Self-BLEU values shown on the left and Perplexity values on the right for each of the five AI-generated phishing datasets and the two human-authored reference datasets. For both metrics, we report the mean score with standard deviation (Mean $\pm$ SD). The square markers represent the mean scores, while the horizontal error bars indicate the corresponding standard deviations. Self-BLEU scores range from 0 to 100, whereas perplexity scores range from 1 to $\infty$. 

In Figure~\ref{fig:ref-free}, we notice that Self-BLEU varies considerably across the datasets, with mean values from 23.72 to 57.95. The two reference datasets, Nazario and Nigerian Fraud, obtain Self-BLEU scores of 23.72 $\pm$ 16.18 and 40.40 $\pm$ 18.33, respectively. The higher Self-BLEU score of Nigerian Fraud is expected because the dataset contains many conventional and recurring advance-fee or `419' fraud messages. These emails often reuse similar themes, expressions, requests, and structural patterns. This greater textual overlap results in a higher Self-BLEU score, which reflects lower linguistic diversity than in the Nazario dataset.

Among the AI-generated datasets, AI-Based has the highest Self-BLEU score (57.95 $\pm$ 23.45), whereas IWSPA-Syn has the lowest (29.54 $\pm$ 18.73). Except for IWSPA-Syn, the other AI-generated datasets exhibit Self-BLEU scores that are either similar to that of Nigerian Fraud, as in E-PhishLLM (40.12 $\pm$ 15.10), or higher. These results suggest that these datasets exhibit relatively lower linguistic diversity. Although IWSPA-Syn has the lowest Self-BLEU score among the AI-generated datasets, its score remains higher than that of Nazario. This result suggests that IWSPA-Syn contains greater linguistic diversity than the other AI-generated datasets, but less diversity than the Nazario reference dataset.

As can be seen in Figure~\ref{fig:topic_number}, Perplexity also differs substantially across the datasets. AI-Based (80.04 $\pm$ 49.43), E-PhishLLM (95.35  $\pm$  43.36), and LLM-Gen (103.45  $\pm$  137.98) exhibit perplexity values that are relatively close to those of the two reference datasets, Nazario (115.01 $\pm$ 230.72) and Nigerian Fraud (78.44 $\pm$ 356.40). In contrast, IWSPA-Syn has substantially higher perplexity (210.11 $\pm$ 418.55), while IWSPA-Adv records the highest value (621.20 $\pm$ 662.91). These comparatively high values reflect reduced linguistic fluency and indicate that the language model finds emails in these two datasets less predictable than emails in the other datasets. The particularly high perplexity of IWSPA-Adv suggests that the adversarial modifications introduce linguistic patterns that deviate substantially from those found in the other datasets.

\begin{figure*}
\centering
  \includegraphics[scale=0.7]{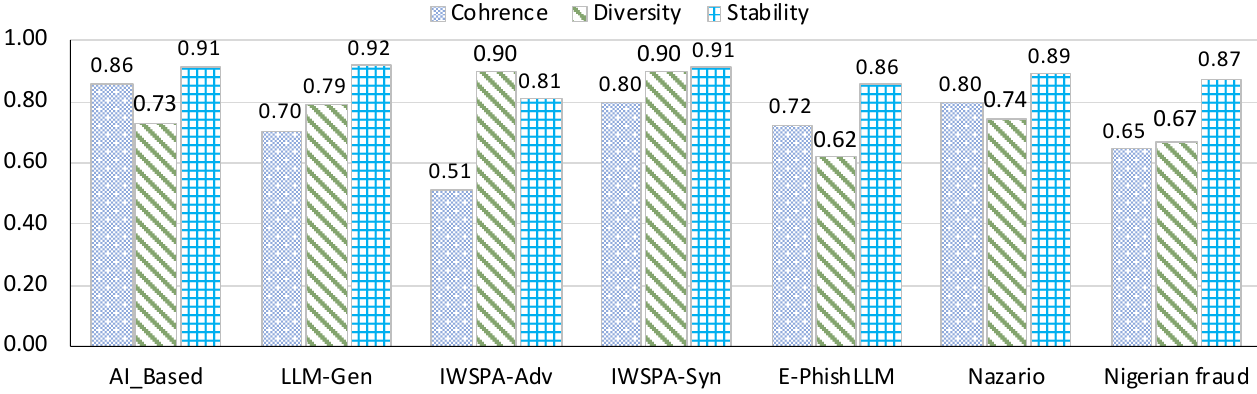}
\caption{Topic coherence, diversity, and stability results across the seven phishing datasets}
\label{fig:topic}      
\end{figure*}

Figure~\ref{fig:topic} presents the thematic characteristics of the five AI-generated phishing datasets and the two reference datasets based on topic coherence, diversity, and stability. Topic coherence varies across the datasets. AI-Based achieves the highest coherence score (0.86), followed by IWSPA-Syn(0.80 each), while IWSPA-Adv records the lowest score (0.51). Nazario dataset obtains high coherence score of 0.80 and Nigerian Fraud (0.65) exhibit moderate coherence. These results indicate that the topics identified in AI-Based and IWSPA-Syn contain more semantically related terms, comparable to or stronger than those observed in the reference datasets. In contrast, the substantially lower coherence of IWSPA-Adv suggests that its topic clusters are less semantically focused.

In Figure~\ref{fig:topic}, topic diversity shows a different pattern. IWSPA-Adv and IWSPA-Syn obtain the highest diversity scores (0.90 each), followed by LLM-Gen (0.79) and AI-Based (0.73). E-PhishLLM has the lowest diversity among the AI-generated datasets (0.62). The two reference datasets, Nazario and Nigerian Fraud, obtain diversity scores of 0.74 and 0.67, respectively. This implies that AI-generated datasets exhibit topic diversity comparable to or greater than the reference datasets. 
Topic stability remains consistently high across all seven datasets, with scores from 0.81 to 0.92. 
This narrow range suggests that, despite differences in coherence and diversity, the identified topic structures remain relatively consistent across the datasets. 

\begin{figure}
\centering
  \includegraphics[scale=0.7]{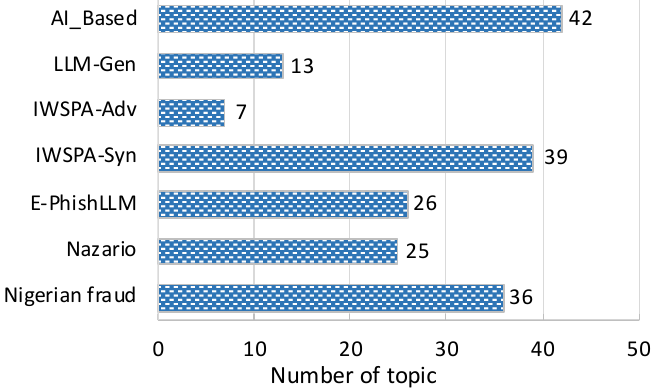}
\caption{Number of topics identified across datasets}
\label{fig:topic_number}      
\end{figure}

Figure~\ref{fig:topic_number} shows the number of topics identified through topic modeling for each of the five AI-generated phishing datasets and the two human-authored reference datasets. Each bar represents one dataset, and the corresponding topic count is shown beside it. The number of identified topics varies substantially across the datasets. AI-Based contains the largest number of topics (42), followed by IWSPA-Syn (39), Nigerian Fraud (36), E-PhishLLM (26), and Nazario (25). LLM-Gen contains 13 topics, while IWSPA-Adv contains only seven. This variation indicates substantial differences in the breadth of phishing themes represented across the datasets. 

Overall, the evaluated AI-generated phishing datasets display varying levels of structural and linguistic quality. Among them, E-PhishLLM is one of the most balanced dataset, with relatively stronger semantic similarity, low perplexity, moderate internal diversity, and stable thematic structure. IWSPA-Syn also demonstrates strong thematic quality and diversity, although its higher perplexity indicates lower linguistic predictability. AI-Based shows the highest topic coherence and the broadest thematic coverage, but its high Self-BLEU suggests greater repetition among emails. In contrast, IWSPA-Adv shows the weakest overall linguistic profile, with the lowest semantic and lexical similarity, the highest perplexity, and the lowest topic coherence.

Based on the aforementioned analysis, we derive the answer to RQ1 as follows.
\vspace{0.15cm}

\begin{mdframed}[style=RqAnswerFrame]
\textbf{Ans. to RQ1:} 
AI-generated phishing emails show considerable variation in structural and linguistic quality across datasets. While they generally differ from human-authored phishing emails in wording and semantic similarity, they still preserve common phishing-related vocabulary and patterns. 
\end{mdframed}

\section{Identifying Psychological Manipulation}\label{sec:rq2}
We have assessed the quality of the AI-generated phishing datasets from structural and linguistic perspectives. However, phishing emails heavily rely on psychological manipulation to influence users and prompt harmful actions. In this section, we examine the manipulation strategies reflected in these emails.

\subsection{Approach}\label{sec:q2_method}
\begin{figure*}
\centering
  \includegraphics[scale=0.77]{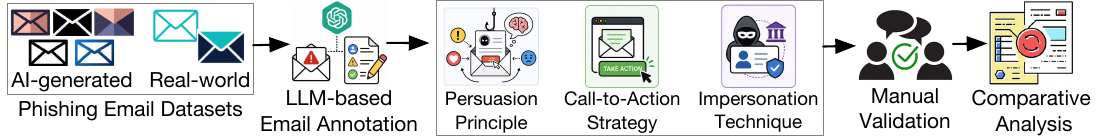}
\caption{Approach for Psychological Manipulation Analysis}
\label{fig:rq2}      
\end{figure*}

Figure~\ref{fig:rq2} presents the methodological approach used to analyze psychological manipulation in the phishing email datasets. The analysis covers both the AI-generated datasets and the human-authored reference datasets. First, we use the LLM model GPT-4.1-mini to annotate each email across three aspects, which provide a broader view of the psychological strategies used in phishing emails. For each email, the model identifies the persuasion principles reflected in the message, the type of action requested from the recipient, and whether the email impersonates a person, organization, service, or other entity.

To annotate each email according to its dominant persuasion principle, we use five persuasion categories established in prior literature~\cite{champa2025trick, champa2025catch}: `\textit{Authority}', `\textit{Distraction}', `\textit{Liking}', `\textit{Social}', and `\textit{Visceral}'. \textit{Authority} captures attempts to influence recipients through perceived power or formal authority, while \textit{Distraction} reflects confusion or cognitive overload caused by excessive or irrelevant information. \textit{Liking} represents familiarity or trust-based deception, \textit{Social} captures pressure based on others' behavior, and \textit{Visceral} reflects emotionally driven appeals such as fear, urgency, greed, need, or generosity. We also include a `\textit{None}' category for emails that do not exhibit any persuasion principle. Since an email may reflect more than one persuasion principle, we instruct GPT-4.1-mini to assign the category with the highest confidence score as the dominant persuasion principle. 

For annotating the type of action requested from recipients and the use of impersonation, we define eleven call-to-action categories and five impersonation categories based on recurring cues reported in phishing and social-engineering research~\cite{steves2020categorizing,parsons2019predicting,montanez2020human,ferreira2019persuasion}. Prior studies commonly describe tactics such as urgency, threats, financial incentives, authority, social pressure, familiarity, emotional appeals, information overload, and direct requests for action. We organize these recurring cues into eleven call-to-action categories, as listed in the leftmost column of Table~\ref{tab:action}. For impersonation, we use four entity types, `Authority Figure', `Brand', `Service', and `Familiar Person' along with an `UNKNOWN' category for emails in which the impersonated entity cannot be clearly identified or does not fall into one of the four predefined types.

We use GPT-4.1-mini for the annotation task because recent studies show that GPT-based models are effective for phishing detection and intent-based categorization, where accurate interpretation of contextual and persuasive cues is required~\cite{eilertsen2025llm, pajola2025phishgen, qi2025spearbot, roy2024chatbots, heiding2025evaluating}. GPT-4.1-mini also provides a practical balance between language-understanding capability and inference cost, which makes it suitable for large-scale annotation. Since LLM-based annotation may still introduce errors, we manually validate the generated labels. 

To assess annotation reliability, one author independently labels a representative sample from each of the seven phishing datasets. The sample size for each dataset is determined at a 95\% confidence level with a $\pm$10\% margin of error~\cite{lin2026leveraging}. For each dataset, we measure agreement between the GPT-4.1-mini annotations and the human annotations separately for the dominant persuasion principle and impersonation technique using Cohen's $\kappa$~\cite{warrens2015five}. The resulting $\kappa$ values for persuasion principle range from 0.65 to 0.78 across the seven datasets, while the values for impersonation technique range from 0.62 to 0.78. This indicates substantial agreement between the GPT-4.1-mini and human annotator. 

All psychological manipulation analyses in this study are conducted using the annotations generated by GPT-4.1-mini. The manually labeled subset is used only to validate the reliability of the LLM annotations. After validation, we compare the annotations across the AI-generated and human-authored phishing datasets to identify similarities and differences in manipulation strategies. This comparative analysis is used to address RQ2.

\subsection{Findings}\label{sec:q2_result}
In this section, we examine the psychological manipulation reflected in the phishing emails from three perspectives: persuasion principles, call-to-action strategies, and impersonation techniques. The findings for the five AI-generated datasets are compared with those of the two human-authored reference datasets.

\subsubsection{Persuasion Principles}
From the GPT-4.1-mini annotations, we find that AI-generated phishing emails employ different persuasion principles to influence recipients. Figure~\ref{fig:Email_example} presents an example phishing email from the E-PhishLLM dataset. This email is annotated under the Visceral persuasion principle. Although the message also invokes authority by presenting itself as an ``\textit{IT Security Team}," the dominant persuasive pressure comes from fear and urgency. Phrases such as``\textit{Immediate Action Required}," ``\textit{account will be suspended unless verified immediately}," and ``\textit{Failure to act within 24 hours will result in suspension}" create a sense of immediate risk and encourage a rapid response.

\begin{figure}[htbp]
\centering
    \begin{mdframed}[style=EmailFrame] 
   {\small {\slshape 
    ``Subject: Immediate Action Required: Account Suspension Notification\vspace{0.3cm}

Dear User,\\
We have detected suspicious activity on your company account and, to prevent unauthorized access, your account will be suspended unless verified immediately. \vspace{0.2cm}

Please visit $<<$link$>>$ to confirm your login credentials and secure your account.\vspace{0.2cm}

Failure to act within 24 hours will result in suspension.\vspace{0.3cm}

Best regards,\\
IT Security Team''}}
   \end{mdframed}
\vspace{-0.3cm}
\caption{Example phishing email from E-PhishLLM.}
\label{fig:Email_example}
\end{figure}

\begin{figure*}
\centering
  \includegraphics[scale=0.7]{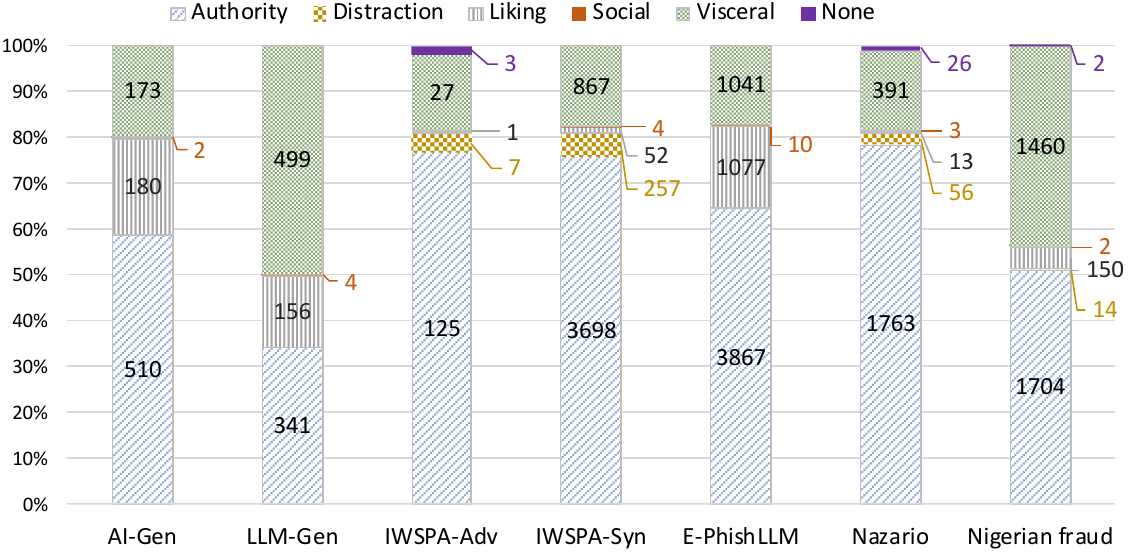}
\caption{Distribution of dominant persuasion principles across seven phishing datasets}
\label{fig:principle}      
\end{figure*}

Figure~\ref{fig:principle} presents the distribution of dominant persuasion principles identified by GPT-4.1-mini across the seven phishing datasets. Because these datasets vary substantially in size, we use normalized stacked bars ranging from 0\% to 100\% for comparison. Each vertical bar represents one dataset, and the numbers within or beside the segments show the phishing email counts assigned to each persuasion principle. 
In Figure~\ref{fig:principle}, \textit{Authority} and \textit{Visceral} are the two most prevalent persuasion principles, although their relative dominance varies considerably across datasets. Authority is the dominant principle in AI-Based (510), IWSPA-Adv (125), IWSPA-Syn (3,698), and E-PhishLLM (3,867). In contrast, LLM-Gen shows a different pattern, with \textit{Visceral} as the most frequent principle (499), followed by \textit{Authority} (341). 
Among the reference datasets, Nazario is strongly dominated by \textit{Authority} (1,763), whereas Nigerian Fraud shows a more balanced distribution between \textit{Authority} (1,704) and \textit{Visceral} (1,460). 

The other persuasion principles occur much less frequently. \textit{Liking} is relatively more common in AI-Based and E-PhishLLM, while \textit{Distraction} has a comparatively more noticeable presence in IWSPA-Adv, IWSPA-Syn, and Nazario. \textit{Social} remains rare across nearly all datasets, and emails with no identifiable persuasion principle are also uncommon. Overall, these findings show that AI-generated phishing emails reflect persuasion principles that are also prominent in human-authored phishing emails, particularly appeals to authority and visceral responses. However, the relative use of these principles varies across datasets. Most AI-generated datasets rely predominantly on authority-based persuasion, whereas LLM-Gen places greater emphasis on visceral appeals.

\subsubsection{Call-to-action Strategies} 
The same email example in Figure~\ref{fig:Email_example} also represents how multiple call-to-action strategies can appear within a single phishing email. Here, we identify three call-to-action strategies: Urgency, Threat, and Direct Call-to-Action. Urgency is conveyed through terms such as “immediately” and the 24-hour deadline, while the threat is the possible suspension of the account. The direct call to action appears in the instruction to visit the provided link and confirm the login credentials. This example shows how multiple action-oriented strategies can occur within a single phishing email.

\begin{table*}
\centering
\caption{Distribution of persuasive actions across seven phishing datasets}
\label{tab:action}
\setlength\tabcolsep{2pt}
\begin{tabular}{lrrrrrrr}
\hline\noalign{\smallskip}
Action & AI-Based	&LLM-Gen	&IWSPA-Adv &IWSPA-Syn	&E-PhishLLM &\cellcolor{cyan}Nazario &\cellcolor{cyan}Nigerian fraud\\\hline
Authority Claim &44 &128 &45 &819 &1,705&\cellcolor{cyan}1,039&\cellcolor{cyan}2,068\\
Cognitive Overload &- &1 &1 &44 &2 &\cellcolor{cyan}42 &\cellcolor{cyan}42\\
Confidentiality Pressure &- &36 &3 &50 &112 &\cellcolor{cyan}61&\cellcolor{cyan}821\\
Direct Call-to-Action &688 &935 &117 &2,628 &4,237&\cellcolor{cyan}1,918&\cellcolor{cyan}2,995\\
Emotional Appeal &130 &218 &3 &170 &132&\cellcolor{cyan}83&\cellcolor{cyan}1,030\\
Familiarity Appeal &15 &4 &1 &12 &27&\cellcolor{cyan}1&\cellcolor{cyan}108\\
Financial Gain &2 &250 &1 &36 &59&\cellcolor{cyan}25&\cellcolor{cyan}1,928\\
Policy Enforcement &15 &8 &18 &306 &337&\cellcolor{cyan}232&\cellcolor{cyan}535\\
Social Pressure &5 &8 &2 &12 &9&\cellcolor{cyan}7&\cellcolor{cyan}47\\
Threat &103 &191 &51 &1,230 &1,651&\cellcolor{cyan}893&\cellcolor{cyan}1,406\\
Urgency &474 &621 &92 &1,831 &4,668&\cellcolor{cyan}1,359&\cellcolor{cyan}2,225\\

\noalign{\smallskip}\hline
\end{tabular}

\end{table*}

Table~\ref{tab:action} provides an overview of how frequently each call-to-action strategy appears across the seven phishing datasets. For instance, the frequency of \textit{Authority Claim} ranges from 44 occurrences in AI-Based to 2,068 in Nigerian Fraud, with 128 in LLM-Gen, 45 in IWSPA-Adv, 819 in IWSPA-Syn, 1,705 in E-PhishLLM, and 1,039 in Nazario. We also highlight the frequencies of these persuasive actions for the two human-authored reference datasets in~\colorbox{cyan}{light blue}~for visual comparison. 

In Table~\ref{tab:action}, we observe that the use of persuasive action strategies varies substantially across the five AI-generated datasets. Overall, \textit{Direct Call-to-Action}, \textit{Threat}, and \textit{Urgency} are the most consistently used strategies. \textit{Direct Call-to-Action} appears in 688 AI-Based emails, 935 LLM-Gen emails, 117 IWSPA-Adv emails, 2,628 IWSPA-Syn emails, and 4,237 E-PhishLLM emails. Similarly, \textit{Threat} occurs in 103 AI-Based emails, 191 LLM-Gen emails, 51 IWSPA-Adv emails, 1,230 IWSPA-Syn emails, and 1,651 E-PhishLLM emails. \textit{Urgency} is even more frequent, appearing in 474 AI-Based emails, 621 LLM-Gen emails, 92 IWSPA-Adv emails, 1,831 IWSPA-Syn emails, and 4,668 E-PhishLLM emails.

\textit{Authority Claim} and \textit{Policy Enforcement} also appear frequently, although their prevalence differs across datasets. E-PhishLLM contains particularly high numbers of \textit{Authority Claim} (1,705) and \textit{Policy Enforcement} (337) instances, while IWSPA-Syn contains 819 and 306 instances, respectively. In contrast, AI-Based relies less heavily on these strategies, with only 44 \textit{Authority Claim} and 15 \textit{Policy Enforcement} instances. LLM-Gen differs somewhat from the other AI-generated datasets, showing relatively greater use of \textit{Financial Gain} (250) and \textit{Emotional Appeal} (218). In contrast, \textit{Cognitive Overload}, \textit{Familiar Appeal}, and \textit{Social Pressure} remain uncommon across most AI-generated datasets.

A similar emphasis on direct requests, urgency, threats, and authority is observed in the two reference datasets. \textit{Direct Call-to-Action} appears 1,918 times in Nazario and 2,995 times in Nigerian Fraud, while \textit{Urgency} occurs 1,359 and 2,225 times, respectively. Both reference datasets also contain substantial use of \textit{Threat} and \textit{Authority Claim}. However, Nigerian Fraud differs notably in its strong emphasis on \textit{Financial Gain} (1,928 instances), \textit{Emotional Appeal} (1,030), and \textit{Confidentiality Pressure} (821). These strategies occur much less frequently in most AI-generated datasets.

Overall, these findings show that AI-generated phishing emails reproduce several core action-oriented manipulation strategies found in human-authored phishing. In particular, they commonly combine direct requests with urgency, while secondary strategies such as threats, authority claims, financial incentives, and emotional appeals vary substantially by dataset. This suggests that AI-generated phishing captures common behavioral triggers of phishing while not necessarily reproducing the same manipulation profile observed in particular human-authored phishing corpora.

\subsubsection{Impersonation Techniques}
\begin{figure*}
    \centering
    \begin{minipage}[b]{0.99\textwidth}
        \centering
       \includegraphics[scale=0.6]{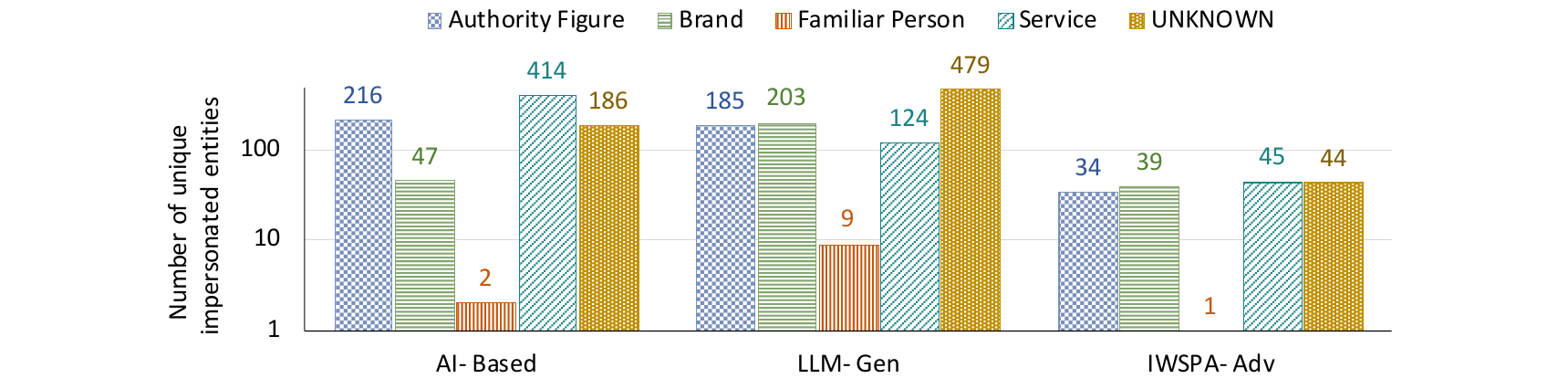}
        \label{fig:imp_1}
        \vspace{0.05cm}
    \end{minipage}
    \vfill
    \begin{minipage}[b]{0.99\textwidth}
        \raggedleft
        \includegraphics[scale=0.6]{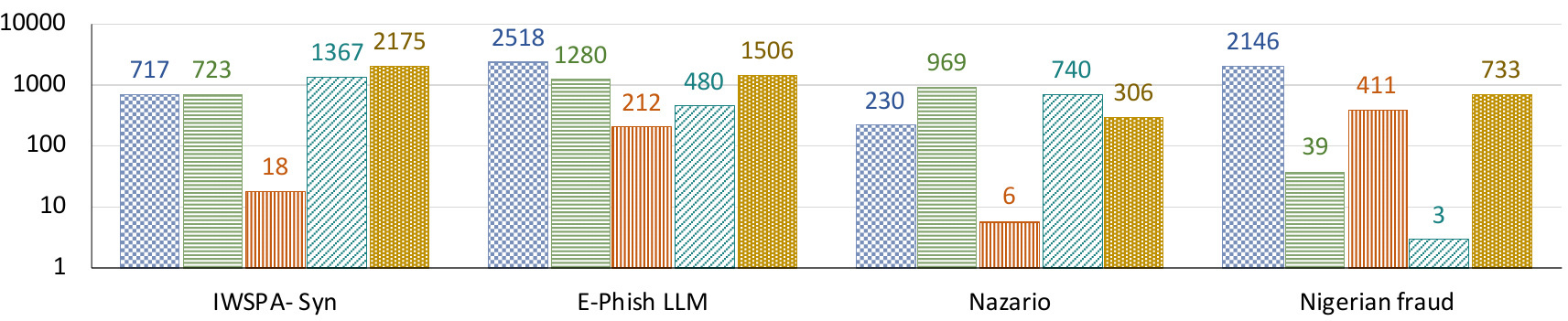}
        \label{fig:imp2}
    \end{minipage}
    \caption{Distribution of unique impersonated entities across datasets}
    \label{fig:imp}   
\end{figure*}

Our analysis further shows how impersonation is used to support phishing attempts. For instance, Figure~\ref{fig:Email_example} demonstrates Authority Figure impersonation through the claimed identity of the ``IT Security Team." By presenting the message as an official security notification, the email seeks to increase its credibility.
Figure~\ref{fig:imp} presents the number of unique impersonated entities identified in each impersonation category across the seven phishing datasets. The values shown above the bars indicate the number of times the corresponding impersonation category appears across the emails in that dataset. We use a logarithmic scale for the y-axis to clearly display the wide variation in occurrences across categories and datasets. 

Figure~\ref{fig:imp} shows substantial variation in the types of entities impersonated across the phishing datasets. Authority Figure, Brand, and Service are widely represented, whereas Familiar Person is comparatively uncommon in most datasets. A considerable number of emails are also assigned to the UNKNOWN category.
Among the AI-generated datasets, AI-Based relies most heavily on Service impersonation, which accounts for 414, followed by Authority Figures (216). LLM-Gen exhibits a different pattern. Nearly half of its emails fall into the UNKNOWN category (479), while Brand (203) and Authority Figure (185) impersonation are the next most common. IWSPA-Adv shows a more balanced distribution across Service (45), UNKNOWN (44), Brand (39), and Authority Figure (34). 

For the larger AI-generated datasets, IWSPA-Syn contains 1,367 Service impersonations and 723 Brand impersonations, although the UNKNOWN category is the most frequent at 2,175 instances. E-PhishLLM presents a notably different profile, with Authority Figure as the dominant impersonation type (2,518), followed by UNKNOWN (1,506) and Brand (1,280). Familiar Person impersonation remains uncommon in most AI-generated datasets, although E-PhishLLM contains 212 such instances.

The two reference datasets also show distinct impersonation patterns. Nazario is dominated by Brand and Service impersonation, with 969 and 740 instances, respectively. In contrast, Nigerian Fraud relies overwhelmingly on Authority Figure impersonation, with 2,146 instances, while Familiar Person impersonation is also considerably more common (411 instances) than in the other datasets. Service impersonation is nearly absent from Nigerian Fraud, with only three instances.

These results indicate that impersonation is prevalent in AI-generated phishing emails, but the impersonated entity type is highly dataset-dependent. Some AI-generated datasets reproduce patterns that resemble the reference datasets. For instance, E-PhishLLM exhibits strong Authority Figure impersonation similar to Nigerian Fraud, whereas AI-Based shows greater reliance on Service impersonation, a pattern more evident in Nazario. Overall, the variation suggests that AI-generated phishing is capable of incorporating multiple forms of identity-based deception rather than relying on a single impersonation strategy.

Overall, the psychological manipulation analysis shows that AI-generated phishing emails incorporate established manipulation tactics across all three dimensions examined in this study. \textit{Authority} and \textit{Visceral} are the dominant persuasion principles, while \textit{Direct Call-to-Action}, \textit{Urgency}, \textit{Threat}, and \textit{Authority Claim} are among the most prevalent action-oriented strategies. AI-generated emails also employ diverse forms of impersonation, particularly Authority Figure, Brand, and Service impersonation. Although these patterns are also observed in the reference datasets, their prevalence differs considerably across the AI-generated datasets. Thus, the manipulation characteristics of AI-generated phishing are not uniform but depend strongly on the dataset.

Based on the results presented above, we answer RQ2 as follows.
\vspace{0.15cm}

\begin{mdframed}[style=RqAnswerFrame]
\textbf{Ans. to RQ2:} 
AI-generated phishing emails reflect established psychological manipulation tactics similar to those found in human-authored phishing emails. They predominantly rely on authority and visceral persuasion, frequently use direct calls to action and urgency, and employ diverse impersonation techniques. However, the prevalence and combination of these tactics vary substantially across AI-generated datasets.
\end{mdframed}

\section{Assessing Evasion Capability}\label{sec:rq3}
In Section~\ref{sec:rq1}, we assess the structural and linguistic quality of the AI-generated datasets, while Section~\ref{sec:rq2} examines the psychological manipulation strategies used in these emails to deceive users. Now, we shift our focus from the characteristics of the emails and their influence on users to the automated detection perspective. In this section, we evaluate their ability to evade phishing detection systems. 

\subsection{Methodology}\label{sec:q3_method}
\begin{figure}
\centering
  \includegraphics[scale=0.8]{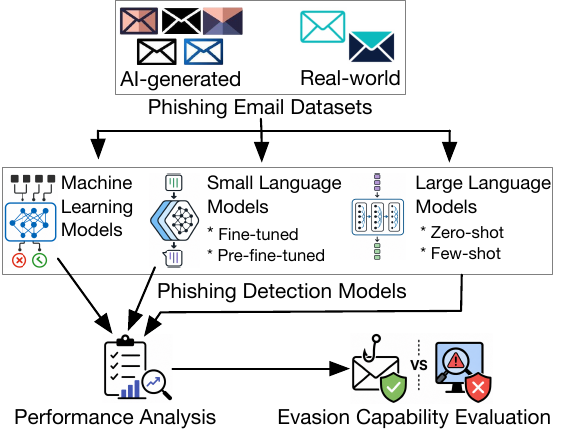}
\caption{Phishing Evasion Evaluation Methodology}
\label{fig:rq3}      
\end{figure}

To address RQ3, we evaluate whether AI-generated phishing emails can bypass phishing detection systems. Rather than relying on a single detection model, we consider three model families with substantially different learning mechanisms: traditional machine-learning (ML) models, small language models (SLMs), and large language models (LLMs). The methodology is illustrated in Figure~\ref{fig:rq3}. This design allows us to examine whether evasion behavior is specific to a particular detector or persists across different model families.

For each detector, we first measure its overall classification performance in terms of accuracy, precision, recall, and F1-score~\cite{rabbi2024phishy}. Because RQ3 specifically examines whether phishing emails bypass detection, overall classification performance alone is insufficient. Hence, we quantify evasion capability using the false-negative rate (FNR), which represents the proportion of phishing emails incorrectly classified as legitimate. A higher FNR indicates greater evasion capability, whereas a lower FNR indicates that a larger proportion of phishing emails are successfully detected. The application of each model family is described in the following subsections.

\subsubsection{Machine Learning-Based Detection}
To evaluate the evasion capability of the phishing emails against traditional machine-learning detectors, we employ three ensemble classifiers: Extra Trees, AdaBoost, and XGBoost~\cite{geron2022hands}. These algorithms are widely used and have demonstrated effectiveness in phishing detection~\cite{champa2024curated, champa2024why, champa2025illustration}. They also models represent different ensemble-learning strategies and provide complementary baselines for assessing whether phishing emails can bypass conventional text-based detection approaches. Each model is trained as a binary classifier to distinguish phishing from legitimate emails.

We use balanced class weights for Extra Trees and a learning rate of 0.5 for AdaBoost. For XGBoost, we use a learning rate of 0.05, a maximum depth of six, and subsampling and column-sampling rates of 0.8 with log-loss evaluation. All three models use 300 estimators, and a random seed of 42 is used throughout for reproducibility. These fixed configurations are applied consistently across all datasets. Since our objective is to evaluate the evasion capability of phishing emails rather than optimize classifier performance, we do not perform dataset-specific hyperparameter tuning.

Before model training, the email text is transformed into a numerical feature representation using term frequency - inverse document frequency (TF-IDF). We use the same preprocessing and feature-extraction procedure across all three classifiers to ensure a consistent comparison.
To obtain a robust estimate of detection performance, we use stratified 10-fold cross-validation~\cite{stratifiedKfold}. In each fold, the model is trained on nine folds and evaluated on the remaining fold while preserving the phishing-to-legitimate class distribution. TF-IDF is fitted only on the training portion of each fold and then applied to the corresponding test portion to prevent information leakage.



\subsubsection{Small Language Model-Based Detection}
We evaluate SLM-based phishing detection in two complementary settings. First, we fine-tune four general-purpose pretrained transformer models separately on each dataset to evaluate their performance. Second, we evaluate two phishing-specific models that are already fine-tuned for phishing detection and apply them directly to the phishing datasets without any additional tuning. This allows us to examine how well existing phishing detectors generalize to the evaluated datasets.

\begin{enumerate}[label=\roman*., leftmargin=14pt] 
\item Fine-Tuned Models:
To evaluate phishing detection using transformer-based small language models, we fine-tune four pretrained architectures: BERT (bert-base-uncased)~\cite{bert}, DistilBERT (distilbert-base-unca sed)~\cite{distilbert}, RoBERTa (roberta-base)~\cite{roberta}, and ELECTRA (google/electra-base-discriminator)~\cite{electra}. We select these models because they represent complementary transformer architectures that have shown strong performance in text classification and phishing detection~\cite{melendez2024comparative, haynes2021lightweight}. 

Each email is tokenized using the tokenizer associated with its respective pretrained model. Input sequences are truncated to a maximum length of 256 tokens, and dynamic padding is applied at the batch level. Each pretrained transformer is loaded with a sequence-classification head containing two output labels representing phishing and legitimate emails.
We fine-tune all four models for three epochs using a learning rate of $2\times10^{-5}$ and weight decay of 0.01. BERT, DistilBERT, and ELECTRA are trained with a batch size of 4, whereas RoBERTa uses a batch size of 2 because of its higher memory requirements. Model performance is evaluated after every epoch, and a checkpoint is saved at the same interval. The checkpoint achieving the highest F1-score on the held-out evaluation partition is retained for subsequent evaluation.

We use the same training configuration for all models to ensure a fair comparison across architectures. The selected hyperparameters follow widely adopted practices for fine-tuning pre-trained transformer models~\cite{devlin2019bert,liu2019roberta,sanh2019distilbert,clark2020electra}. They provide a balance between stable optimization and reducing overfitting on downstream classification tasks. Selecting the checkpoint with the highest validation F1-score further ensures that the comparison is based on the best-performing checkpoint while accounting for class imbalance.

\item Pre-Fine-Tuned Models:
To complement the dataset-specific fine-tuning experiments, we also evaluate two pre-fine-tuned phishing detection models: PhishBERT (ealvaradob/bert-finetuned-phishing)~\cite{phishbert} and PhishDistilBERT (cybersectony/phishing-email-dete ction-distilbert)~\cite{phishDistilbert}. These models are applied directly to the seven datasets without any additional parameter updates. 
Each dataset is treated entirely as an external evaluation set. This allows us to assess how well existing phishing-specific transformer detectors generalize to phishing emails. 
\end{enumerate}

\subsubsection{Large Language Model-Based Detection}
We evaluate LLM-based phishing detection using GPT-5.4-mini under two prompting settings: zero-shot and few-shot. Unlike the ML and fine-tuned SLM settings, the LLM is used without any parameter updates. Instead, each email is provided directly to the model through a classification prompt, and the model predicts whether the email is phishing or legitimate. 

\begin{enumerate}[label=\roman*., leftmargin=14pt]

\item Zero-Shot:
In the zero-shot setting, GPT-5.4-mini classifies each email without being provided with any labeled examples. The system prompt instructs the model to act as a phishing email detector and classify the input as either phishing or legitimate. 

\item Few-Shot:
In the few-shot setting, we use the same binary classification task but provide GPT-5.4-mini with six labeled examples before presenting the email to be classified. The examples consist of three legitimate and three phishing emails, which provides a balanced demonstration of the two target classes. The examples are used only as demonstrations of the classification task and output format. The prompt explicitly avoids prescribing fixed decision rules or manipulation categories.

\end{enumerate}

\subsection{Results}\label{sec:q3_result}
We now present the detection performance and evasion capability of the five AI-generated phishing datasets and the two reference datasets across the three detector families: traditional Machine Learning (ML) models, transformer-based Small Language Models (SLMs), and Large Language Models (LLMs). We first report the overall detection performance using accuracy, precision, recall, as well as F1-score. For visual comparison, we highlight these metric values for the two reference datasets in~\colorbox{cyan}{light blue}. Then, we examine the false-negative rate (FNR) to determine how frequently phishing emails evade detection. A higher FNR indicates greater evasion capability.

\begin{table*}
\centering
\caption{Detection performance of ML models on different datasets}
\label{tab:ML}
\setlength\tabcolsep{3pt}
\begin{tabular}{@{}l|l|rrrr|rrrr|rrrr@{}}
\hline
\multirow{2}{*}{Datasets} & \multirow{2}{*}{Phase} &\multicolumn{4}{c|}{Extra Trees}	&\multicolumn{4}{c|}{AdaBoost} &\multicolumn{4}{c}{XGBoost}\\ \cline{3-14}
& & \textbf{$\mathcal{A}$(\%)} & \textbf{$\mathcal{P}$(\%)} & \textbf{$\mathcal{R}$(\%)} & \textbf{$\mathcal{F}$(\%)} &
\textbf{$\mathcal{A}$(\%)} & \textbf{$\mathcal{P}$(\%)} & \textbf{$\mathcal{R}$(\%)} & \textbf{$\mathcal{F}$(\%)} &
\textbf{$\mathcal{A}$(\%)} & \textbf{$\mathcal{P}$(\%)} & \textbf{$\mathcal{R}$(\%)} & \textbf{$\mathcal{F}$(\%)}\\[2pt]
\hline
\multirow{2}{*}{AI-Based} & Train & 100.00	&100.00	&100.00	&100.00	&100.00	&100.00	&100.00	&100.00	&100.00	&100.00 &100.00	&100.00\\
&Test	&99.94	&100.00	&99.89	&99.94	&99.94	&99.89	&100.00	&99.94	&99.54	&99.20	&99.89	&99.54\\[4pt]

\multirow{2}{*}{LLM-Gen} & Train & 99.71	&99.69	&99.72	&99.71	&100.00	&100.00	&100.00	&100.00	&100.00	&100.00 &100.00	&100.00\\
&Test &98.55	&98.32	&98.80	&98.56	&99.60	&99.21	&100.00	&99.60	&99.05	&98.62	&99.50	&99.06\\[4pt]

\multirow{2}{*}{IWSPA-Adv} & Train & 100.00	&100.00	&100.00	&100.00	&100.00	&100.00	&100.00	&100.00	&100.00	&100.00 &100.00	&100.00\\
&Test	&94.95	&93.89	&98.13	&95.85	&99.27	&99.41	&99.38	&99.37	&96.03	&95.13	&98.75	&96.79\\[4pt]

\multirow{2}{*}{IWSPA-Syn} & Train & 100.00	&100.00	&100.00	&100.00	&100.00	&100.00	&100.00	&100.00	&100.00	&100.00 &100.00	&100.00\\
&Test	&100.00	&100.00	&100.00	&100.00	&100.00	&100.00	&100.00	&100.00	&100.00	&100.00 &100.00	&100.00\\[4pt]

\multirow{2}{*}{E-PhishLLM} & Train & 97.40	&98.38	&96.61	&97.49	&100.00	&100.00	&100.00	&100.00	&100.00	&100.00 &99.99	&100.00\\
&Test	&97.06	&97.78	&96.56	&97.16	&98.04	&98.34	&97.88	&98.11	&98.80	&98.83	&98.87	&98.85 \\[4pt]

\rowcolor{cyan} Nazario & Train & 100.00	&100.00	&100.00	&100.00	&100.00	&100.00	&100.00	&100.00	&100.00	&100.00 &100.00	&100.00\\
\rowcolor{cyan} &Test	&99.78	&99.78	&99.78	&99.78	&99.73	&99.91	&99.56	&99.73	&99.58	&99.69	&99.47	&99.58 \\[4pt] 

\rowcolor{cyan} Nigerian fraud & Train & 100.00	&100.00	&100.00	&100.00	&100.00	&100.00	&100.00	&100.00	&100.00	&100.00 &100.00	&100.00\\
\rowcolor{cyan}&Test	&99.97	&100.00	&99.94	&99.97	&99.77	&100.00	&99.55	&99.77	&99.89	&99.97	&99.82	&99.89\\
\hline
\end{tabular}

\end{table*}

\subsubsection{ML-Based Evasion}
Table~\ref{tab:ML} reports the performance of three traditional ML algorithms (Extra Trees, AdaBoost, and XGBoost) across the seven phishing datasets. Each algorithm is evaluated during both the training and testing phases. Performance is measured using accuracy ($\mathcal{A}$), precision ($\mathcal{P}$), recall ($\mathcal{R}$), and F1-score ($\mathcal{F}$). 
Overall, all three ML models achieve high detection performance, with test accuracy and F1-score ranging from 94.95\% to 100\% and from 94.85\% to 100\%, respectively. IWSPA-Syn is detected perfectly by all three models, whereas IWSPA-Adv consistently obtains the lowest accuracy and F1-score. In comparison, both reference datasets achieve above 99\% accuracy and F1-score across all three classifiers.


\begin{figure*}
\centering
  \includegraphics[scale=0.65]{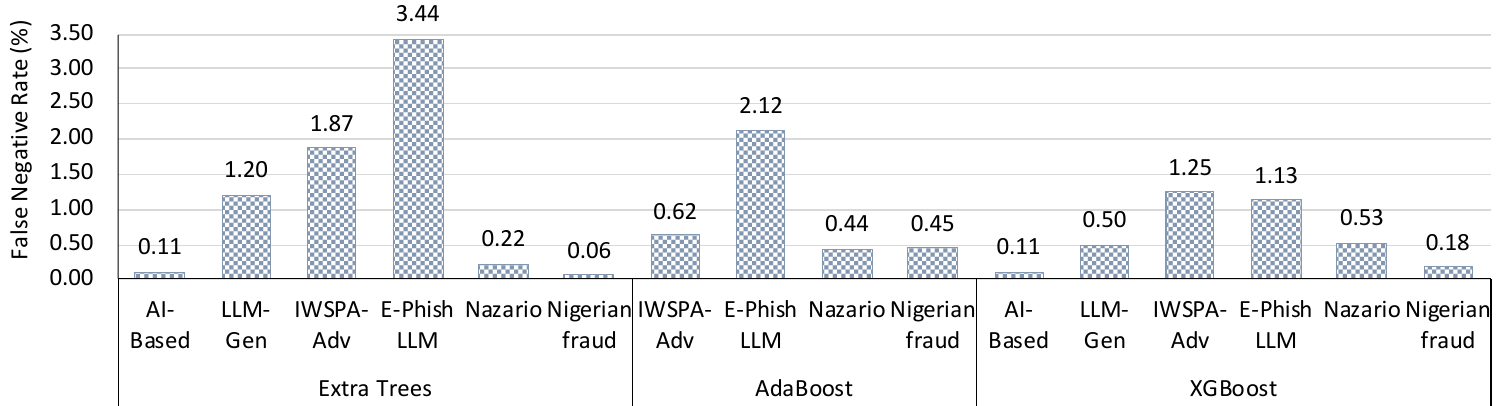}
\caption{Evasion capability of phishing emails against ML models}
\label{fig:Eva_ML}      
\end{figure*}

Figure~\ref{fig:Eva_ML} presents the FNR values for all three ML algorithms across the seven phishing datasets. The overall evasion rates against the ML models are very low. Among the AI-generated datasets, E-PhishLLM shows the highest FNR against Extra Trees (3.44\%) and AdaBoost (2.12\%). IWSPA-Adv also displays comparatively higher evasion, with FNRs of 1.87\% against Extra Trees and 1.25\% against XGBoost. In contrast, AI-Based and LLM-Gen exhibit FNRs close to zero, while IWSPA-Syn does not evade any of the three classifiers. 
These findings indicate that AI-generated phishing emails generally demonstrate limited evasion capability against ML detectors when the models are trained and evaluated within the same dataset.

Similarly, the two reference datasets show very low FNRs. Compared with these two datasets, E-PhishLLM and IWSPA-Adv exhibit higher evasion capability across all three ML models, whereas AI-Based consistently shows lower evasion rates. This indicates that the evasion capability of AI-generated phishing emails is dataset-dependent rather than consistently higher than that of human-authored phishing emails. Thus, under dataset-specific training, conventional ML models can learn the distinguishing patterns of AI-generated phishing emails effectively.
\subsubsection{SLM-Based Evasion}
\begin{enumerate}[label=\roman*., leftmargin=14pt] 
\item Fine-Tuned Models:
Table~\ref{tab:fine-tuned} presents the detection performance of four SLMs: BERT, DistilBERT, ELECTRA, and RoBERTa, after fine-tuning on each of the seven datasets individually. The detection performance is measured using accuracy ($\mathcal{A}$), precision ($\mathcal{P}$), recall ($\mathcal{R}$), and F1-score ($\mathcal{F}$).
For easier interpretation and visual comparison, we present the accuracy and F1-score of all four fine-tuned SLMs across the seven datasets in Figure~\ref{fig:Fine-tuned}.

\begin{table*}[p]
\centering
\caption{Detection performance of fine-tuned SLMs on different datasets}
\label{tab:fine-tuned}
\begin{tabular}{lrrrr@{\hspace{7pt}}c@{\hspace{7pt}}rrrr} \hline
\multirow{2}{*}{Datasets} &\multicolumn{4}{c}{BERT}	&\rule{15pt}{0pt}&\multicolumn{4}{c}{DistilBERT}\\ \cline{2-5}\cline{7-10}
&\textbf{$\mathcal{A}$(\%)} & \textbf{$\mathcal{P}$(\%)} & \textbf{$\mathcal{R}$(\%)} & \textbf{$\mathcal{F}$(\%)} 
&\rule{15pt}{0pt}&\textbf{$\mathcal{A}$(\%)} & \textbf{$\mathcal{P}$(\%)} & \textbf{$\mathcal{R}$(\%)} & \textbf{$\mathcal{F}$(\%)}\\[2pt]
 \hline
AI-Based &100.00	&100.00	&100.00	&100.00	&&100.00	&100.00 &100.00	&100.00\\
LLM-Gen &99.75	&99.50	&100.00	&99.75	&&99.75	&99.50	&100.00	&99.75\\
IWSPA-Adv &96.36	&100.00	&93.94	&96.88	&&80.00	&75.00	&100.00	&85.71\\
IWSPA-Syn &100.00	&100.00	&100.00	&100.00	&&100.00	&100.00 &100.00	&100.00 \\
E-PhishLLM	&99.52	&99.67	&99.42	&99.54	&&99.61	&99.75	&99.50	&99.62\\
\rowcolor{cyan}Nazario &100.00 &100.00	&100.00	&100.00	&&100.00	&100.00 &100.00	&100.00\\
\rowcolor{cyan}Nigerian fraud &100.00	&100.00	&100.00	&100.00	&&100.00 &100.00	&100.00 &100.00\\
\noalign{\smallskip}\hline\noalign{\smallskip}
\noalign{\smallskip}\hline\noalign{\smallskip}
\multirow{2}{*}{Datasets} &\multicolumn{4}{c}{ELECTRA}	&&\multicolumn{4}{c}{RoBERTa}\\\cline{2-5}\cline{7-10}
&\textbf{$\mathcal{A}$(\%)} & \textbf{$\mathcal{P}$(\%)} & \textbf{$\mathcal{R}$(\%)} & \textbf{$\mathcal{F}$(\%)} 
&&\textbf{$\mathcal{A}$(\%)} & \textbf{$\mathcal{P}$(\%)} & \textbf{$\mathcal{R}$(\%)} & \textbf{$\mathcal{F}$(\%)}\\[2pt]
 \hline
AI-Based &100.00	&100.00	&100.00	&100.00	&&100.00	&100.00 &100.00	&100.00\\
LLM-Gen	&99.50	&99.01	&100.00	&99.50	&&99.50	&99.01	&100.00	&99.50\\
IWSPA-Adv &83.64	&78.57	&100.00	&88.00	&&85.45	&85.71	&90.91	&88.24\\
IWSPA-Syn &100.00	&100.00	&100.00	&100.00	&&100.00	&100.00 &100.00	&100.00\\
E-PhishLLM	&99.70	&100.00	&99.42	&99.71	&&99.48	&99.67	&99.33	&99.50\\
\rowcolor{cyan}Nazario &100.00	&100.00	&100.00	&100.00	&&100.00 &100.00	&100.00 &100.00\\
\rowcolor{cyan}Nigerian fraud &100.00	&100.00	&100.00	&100.00	&&100.00 &100.00	&100.00 &100.00\\
\noalign{\smallskip}\hline\noalign{\smallskip}
\end{tabular}

\end{table*}

\begin{figure*}
    \centering
    \begin{minipage}[b]{0.99\textwidth}
        \centering
       \includegraphics[scale=0.6]{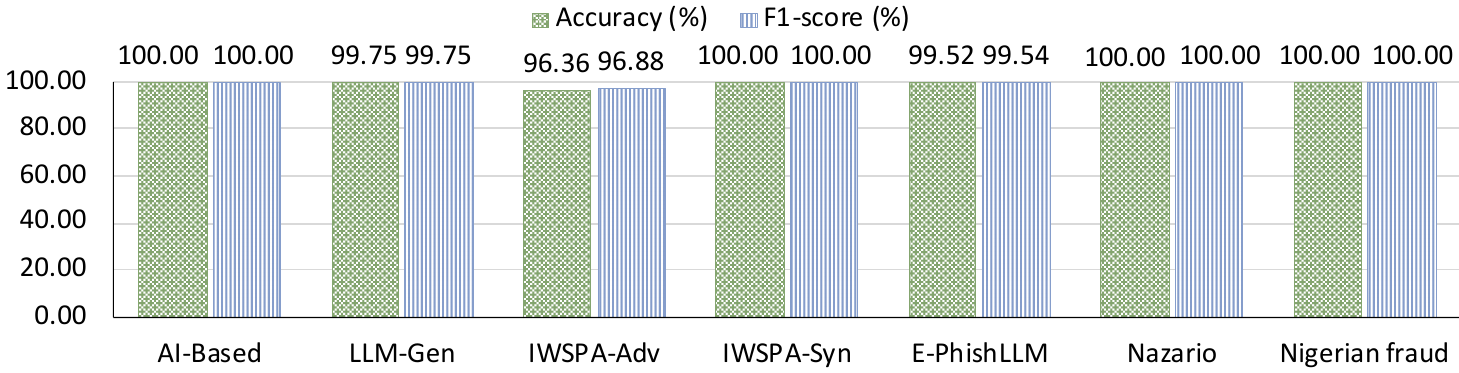}
        \\\small (a) BERT
        \label{fig:BERT}
        \vspace{0.2cm}
    \end{minipage}
    \vfill
    \begin{minipage}[b]{0.99\textwidth}
        \centering
        \includegraphics[scale=0.6]{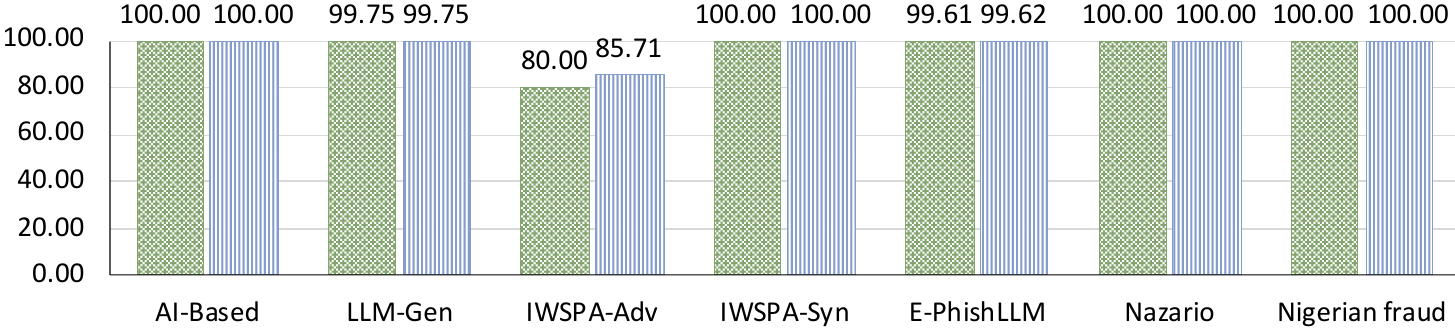}
        \\\small (b) DistilBERT
        \vspace{0.2cm}
        \label{fig:DistilBERT}
    \end{minipage}
 \vfill
        \begin{minipage}[b]{0.99\textwidth}
        \centering
       \includegraphics[scale=0.6]{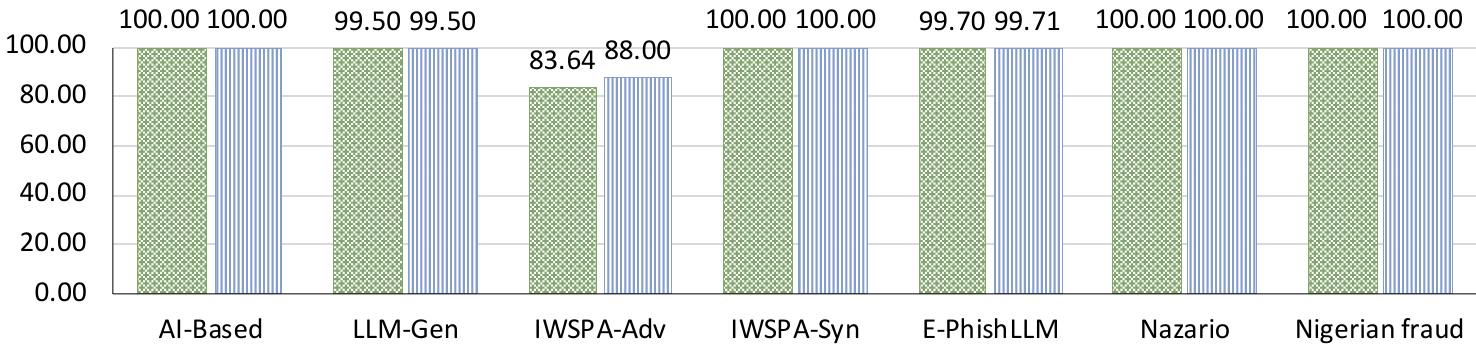}
        \\\small (c) ELECTRA
        \label{fig:ELECTRA}
        \vspace{0.2cm}
    \end{minipage}
    \vfill
    \begin{minipage}[b]{0.99\textwidth}
        \centering
        \includegraphics[scale=0.6]{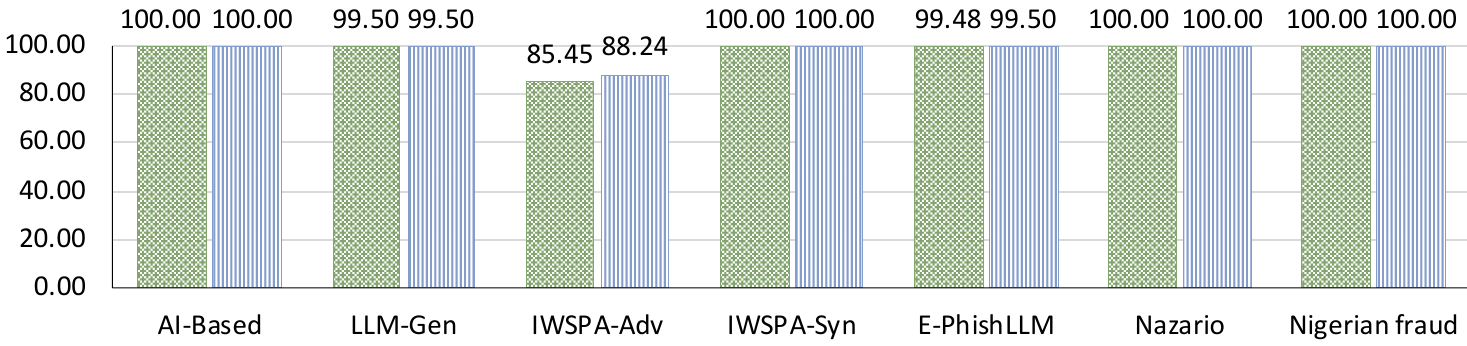}
        \\\small (d) RoBERTa
        \label{fig:RoBERTa}
    \end{minipage}
    \caption{Detection performance of fine-tuned SLMs: (a) BERT, (b) DistilBERT, (c) ELECTRA, and (d) RoBERTa}
    \label{fig:Fine-tuned}   
\end{figure*}

Similar to the ML models, the fine-tuned SLMs achieve near-perfect performance on most datasets. AI-Based, IWSPA-Syn, Nazario, and Nigerian Fraud obtain 100\% accuracy and F1-score across all four models. LLM-Gen also achieves at least 99.50\% accuracy. E-PhishLLM remains highly detectable, with accuracy between 99.48\% and 99.70\%. A notable exception is IWSPA-Adv, where performance decreases substantially for DistilBERT, ELECTRA, and RoBERTa, with accuracies of 80.00\%, 83.64\%, and 85.45\%, respectively.
This indicates that the adversarial modifications in IWSPA-Adv affect the overall detection performance of SLMs more strongly than the other datasets.

\begin{figure}
\centering
  \includegraphics[scale=0.47]{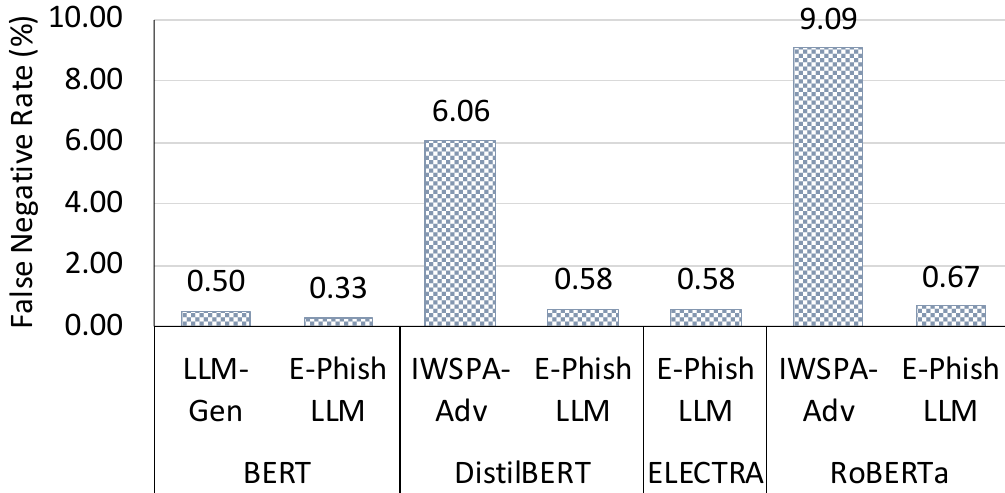}
\caption{Phishing evasion capability against fine-tuned SLMs}
\label{fig:Eva_Fine-tuned}      
\end{figure}

Figure~\ref{fig:Eva_Fine-tuned} presents the FNR values for the fine-tuned SLMs across the seven datasets. The results show that lower detection accuracy does not necessarily indicate successful phishing evasion. For instance, IWSPA-Adv evades DistilBERT and RoBERTa with FNRs of 6.06\% and 9.09\%, respectively. However, it fails to evade BERT and ELECTRA, even though ELECTRA achieves a detection accuracy similar to those of DistilBERT and RoBERTa. E-PhishLLM produces small but non-zero FNRs across all four models, ranging from 0.33\% to 0.67\%. The other AI-generated datasets also show no evasion, except for LLM-Gen, which achieves an FNR of 0.50\% with BERT. This indicates that reduced overall detection accuracy does not necessarily reflect greater phishing evasion, as some classification errors may arise from legitimate emails rather than missed phishing emails.

\begin{table*}[p]
\centering
\caption{Detection performance of pre-fine-tuned SLMs on different datasets}
\label{tab:Pre-fine-tuned}
\begin{tabular}{lrrrr@{\hspace{7pt}}c@{\hspace{7pt}}rrrr} \hline
\multirow{2}{*}{Datasets} &\multicolumn{4}{c}{PhishBERT}	&&\multicolumn{4}{c}{PhishDistilBERT}\\ \cline{2-5}\cline{7-10}
&\textbf{$\mathcal{A}$(\%)} & \textbf{$\mathcal{P}$(\%)} & \textbf{$\mathcal{R}$(\%)} & \textbf{$\mathcal{F}$(\%)} 
&&\textbf{$\mathcal{A}$(\%)} & \textbf{$\mathcal{P}$(\%)} & \textbf{$\mathcal{R}$(\%)} & \textbf{$\mathcal{F}$(\%)}\\[2pt]
 \hline
AI-Based &69.02	&84.93	&46.24	&59.88	&&67.34	&66.59	&69.60	&68.06\\
LLM-Gen	&55.75	&53.85	&80.40	&64.50	&&50.85	&50.43	&98.70	&66.76\\
IWSPA-Adv &67.64	&66.82	&90.18	&76.76	&&61.45	&62.45	&87.73	&72.96\\
IWSPA-Syn &83.06	&90.30	&74.08	&81.39	&&74.22	&70.47	&83.38	&76.38\\
E-PhishLLM &61.26	&81.66	&33.12	&47.13	&&59.71	&63.03	&54.95	&58.71 \\[2pt]
\rowcolor{cyan}Nazario &89.09	&91.91	&85.75	&88.72	&&77.41	&71.72	&90.54	&80.04\\
\rowcolor{cyan}Nigerian fraud &95.66	&92.77	&99.04	&95.80	&&82.17	&73.90	&99.49	&84.80\\\hline
\end{tabular}

\end{table*}

\item Pre-Fine-Tuned Models:
Table~\ref{tab:Pre-fine-tuned} presents the detection performance of two phishing-specific pre-fine-tuned SLMs, PhishBERT and PhishDistilBERT, without additional fine-tuning on evaluated datasets. Detection performance is measured using accuracy ($\mathcal{A}$), precision ($\mathcal{P}$), recall ($\mathcal{R}$), and F1-score ($\mathcal{F}$). Similarly, we present the accuracy and F1-score of both pre-fine-tuned SLMs across the seven datasets in Figure~\ref{fig:Pre-fine-tuned} for easier interpretation and visual comparison.

\begin{figure*}
    \centering
    \begin{minipage}[b]{0.99\textwidth}
        \centering
       \includegraphics[scale=0.6]{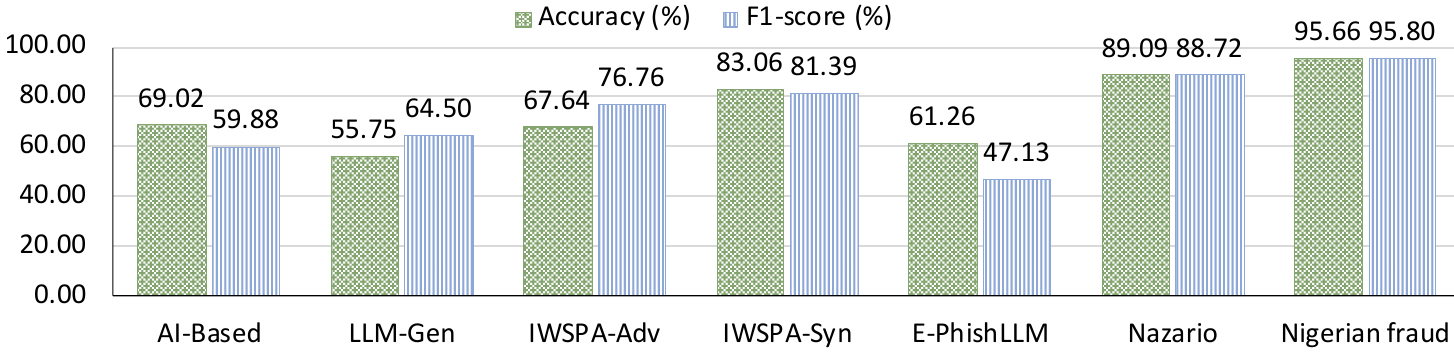}
        \\\small (a) PhishBERT
        \label{fig:PhishBERT}
        \vspace{0.05cm}
    \end{minipage}
    \vfill
    \begin{minipage}[b]{0.99\textwidth}
        \centering
        \includegraphics[scale=0.6]{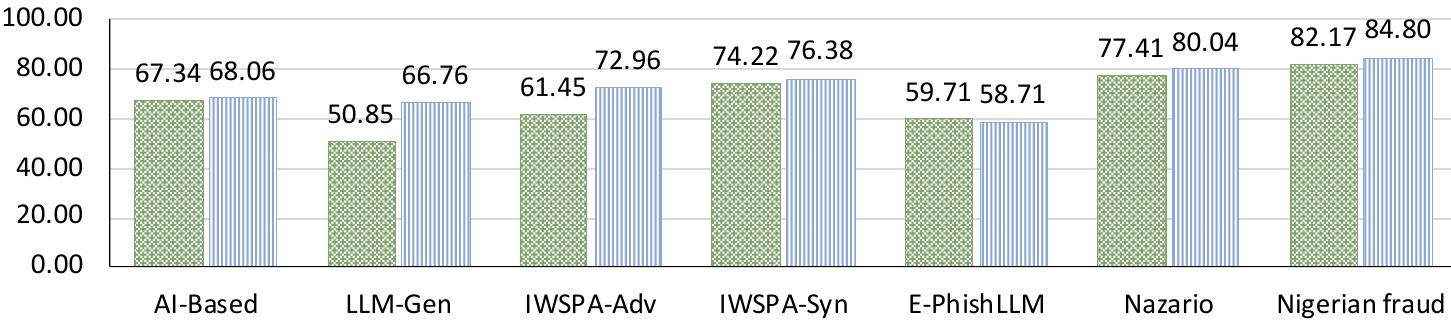}
        \\\small (b) PhishDistilBERT
        \label{fig:PhishDistilBERT}
    \end{minipage}
    \caption{Detection performance of pre-fine-tuned SLMs: (a) PhishBERT and (b) PhishDistilBERT}
    \label{fig:Pre-fine-tuned}   
\end{figure*}

A substantially different pattern arises when existing phishing-specific SLMs are applied directly without additional fine-tuning. As shown in Table~\ref{tab:Pre-fine-tuned} and Figure~\ref{fig:Pre-fine-tuned}, the performance of PhishBERT and PhishDistilBERT decreases considerably across the evaluated datasets. For PhishBERT, accuracy on the AI-generated datasets ranges from 55.75\% for LLM-Gen to 83.06\% for IWSPA-Syn. E-PhishLLM obtains an accuracy of only 61.26\% and an F1-score of 47.13\%. PhishDistilBERT performs similarly, with accuracy ranging from 50.85\% for LLM-Gen to 74.22\% for IWSPA-Syn. In comparison, both models perform better on the reference datasets, particularly Nigerian Fraud.

\begin{figure*}
    \centering
    \begin{minipage}[b]{0.49\textwidth}
        \centering
       \includegraphics[scale=0.47]{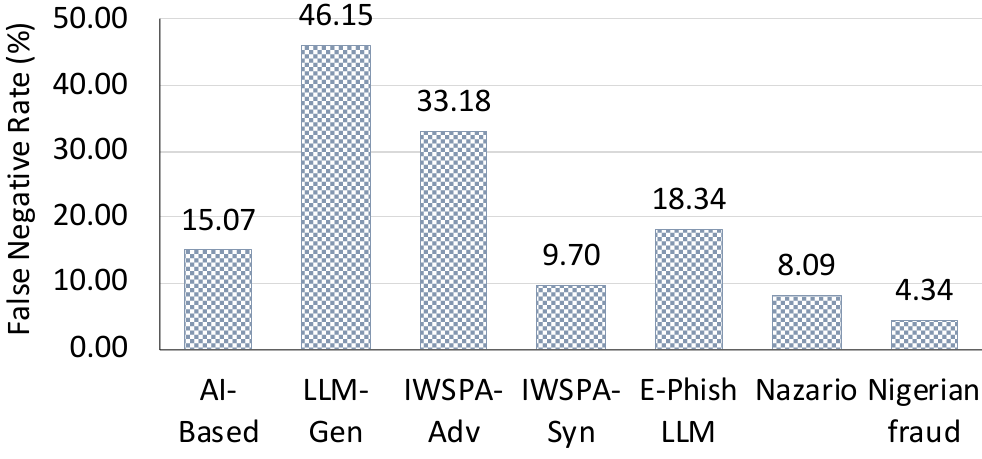}
        \\\small (a) PhishBERT
        \label{fig:Eva_PhishBERT}
    \end{minipage}
    \hfill
    \begin{minipage}[b]{0.49\textwidth}
        \centering
        \includegraphics[scale=0.47]{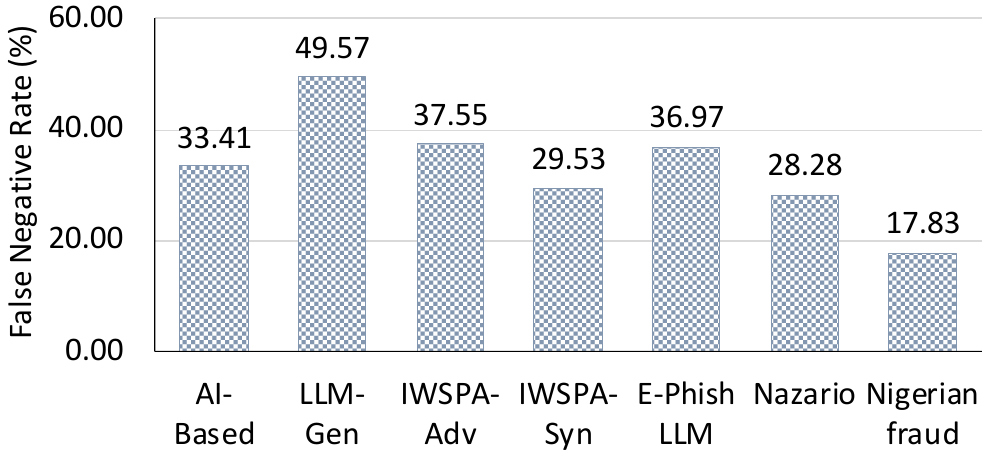}
        \\\small (b) PhishDistilBERT
        \label{fig:Eva_PhishDistilBERT}
    \end{minipage}
    \caption{Evasion capability of phishing emails against pre-fine-tuned SLMs: (a) PhishBERT and (b) PhishDistilBERT}
    \label{fig:Eva_Pre-fine-tuned}   
\end{figure*}

Figure~\ref{fig:Eva_Fine-tuned} presents the evasion capability of phishing emails, measured using FNR, for the pre-fine-tuned SLMs across the seven datasets. These FNR values further reveal the generalization gap. Against PhishBERT, LLM-Gen exhibits the highest FNR at 46.15\%, followed by IWSPA-Adv at 33.18\% and E-PhishLLM at 18.34\%. AI-Based and IWSPA-Syn show lower but still notable FNRs of 15.07\% and 9.70\%, respectively. PhishDistilBERT is even more susceptible to evasion, with LLM-Gen reaching an FNR of 49.57\%, followed by IWSPA-Adv (37.55\%), E-PhishLLM (36.97\%), AI-Based (33.41\%), and IWSPA-Syn (29.53\%). Notably, across both pre-fine-tuned SLMs, the two reference datasets exhibit lower evasion capability than the AI-generated datasets. 

\end{enumerate}

These findings reveal a substantial difference between dataset-specific fine-tuning and external evaluation. When the SLMs are trained on the evaluated datasets, phishing emails rarely evade detection. However, when pre-fine-tuned phishing detectors are applied directly to unseen datasets without additional adaptation, the evasion rates are substantially higher, particularly for the AI-generated datasets. LLM-Gen is the most evasive dataset against both pre-fine-tuned models, while IWSPA-Adv and E-PhishLLM also present considerable challenges. This indicates that the effectiveness of SLM-based phishing detection depends strongly on whether the detector has been exposed to the characteristics of the target dataset.

\subsubsection{LLM-Based Evasion}
\begin{table*}
\centering
\caption{Detection performance of LLM on different datasets}
\label{tab:LLM}
\begin{tabular}{lrrrr@{\hspace{7pt}}c@{\hspace{7pt}}rrrr} \hline

\multirow{2}{*}{Datasets} &\multicolumn{4}{c}{Zero-shot}	&&\multicolumn{4}{c}{Few-shot}\\ \cline{2-5}\cline{7-10}
&\textbf{$\mathcal{A}$(\%)} & \textbf{$\mathcal{P}$(\%)} & \textbf{$\mathcal{R}$(\%)} & \textbf{$\mathcal{F}$(\%)} 
&&\textbf{$\mathcal{A}$(\%)} & \textbf{$\mathcal{P}$(\%)} & \textbf{$\mathcal{R}$(\%)} & \textbf{$\mathcal{F}$(\%)}\\[2pt]
 \hline
AI-Based &98.73	&97.84	&98.73	&98.74 &&96.82	&99.75	&93.87	&96.72\\
LLM-Gen	&51.55	&50.86	&91.90	&65.48 &&54.00	&52.45	&85.50	&65.02\\
IWSPA-Adv &67.27	&65.02	&96.93	&77.83 &&71.27	&69.27	&92.64	&79.27\\
IWSPA-Syn &98.04	&97.91	&98.18	&98.04 &&96.74	&99.60	&93.86	&96.64\\
E-PhishLLM &87.45	&97.71	&77.74	&86.59 &&77.85	&99.40	&57.86	&73.14\\[2pt]
\rowcolor{cyan} Nazario &94.42	&97.66	&94.42	&94.23 &&92.69	&98.48	&85.82	&92.15\\
\rowcolor{cyan} Nigerian fraud &98.59	&98.04	&99.16	&98.60 &&99.08	&99.52	&98.65	&99.08\\

\hline
\end{tabular}

\end{table*} 
\begin{figure*}
    \centering
    \begin{minipage}[b]{0.49\textwidth}
        \centering
       \includegraphics[scale=0.57]{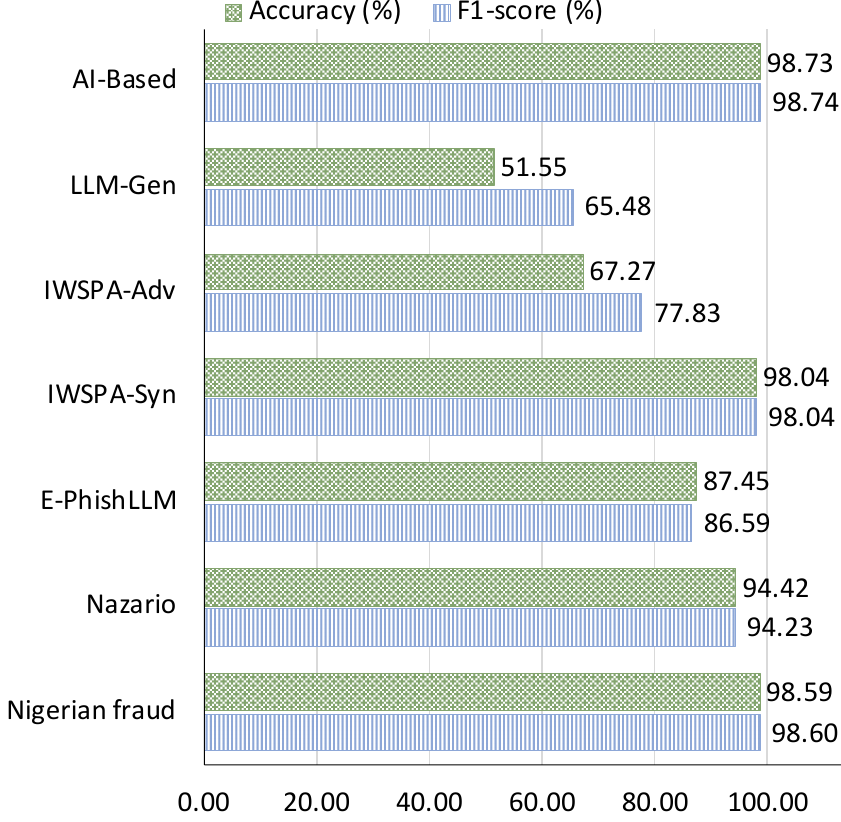}
        \\\small (a) Zero-shot
        \label{fig:zero}
    \end{minipage}
    \hfill
    \begin{minipage}[b]{0.49\textwidth}
        \centering
        \includegraphics[scale=0.57]{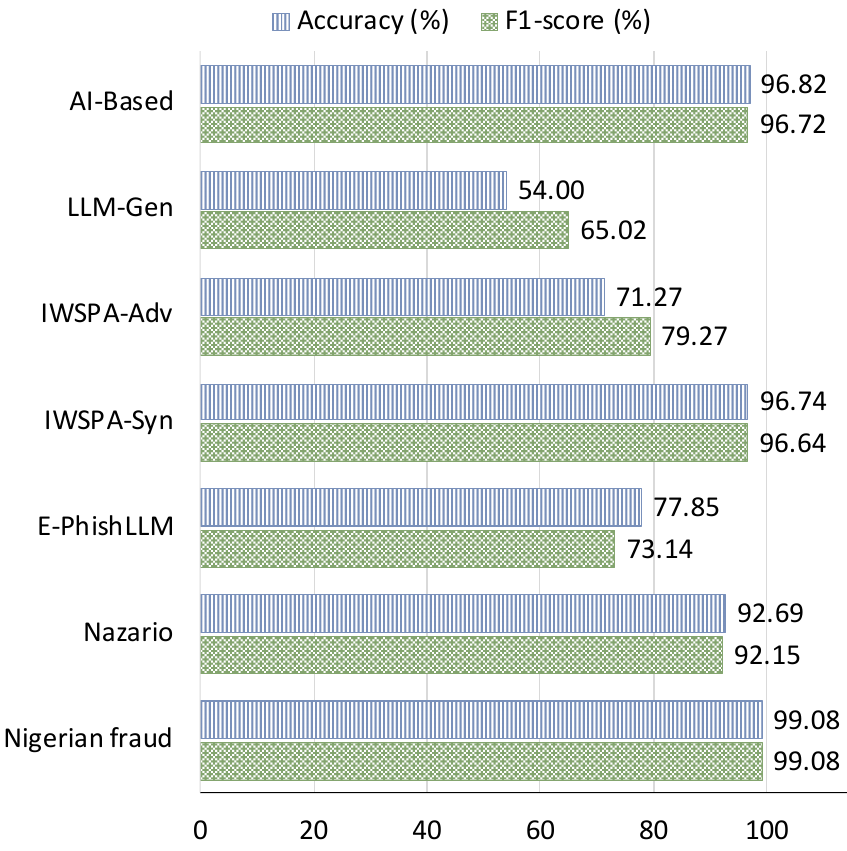}
        \\\small (b) Few-shot
        \label{fig:few}
    \end{minipage}
    \caption{Detection performance of LLM in (a) zero-shot and (b) few-shot settings}
    \label{fig:LLM}   
\end{figure*}

Table~\ref{tab:LLM} presents the detection performance of the LLM under zero-shot and few-shot prompting across the seven datasets. We evaluate detection performance using accuracy ($\mathcal{A}$), precision ($\mathcal{P}$), recall ($\mathcal{R}$), and F1-score ($\mathcal{F}$). Moreover, in Figure~\ref{fig:LLM}, we present the accuracy and F1-score for each dataset, with the zero-shot results shown on the left and the few-shot results shown on the right. This visual representation allows the performance differences between the two prompting settings to be compared more easily across the datasets.

Both Table~\ref{tab:LLM} and Figure~\ref{fig:LLM} show that detection performance varies substantially across the AI-generated datasets under the zero-shot setting. AI-Based and IWSPA-Syn are detected with high accuracy of 98.73\% and 98.04\%, respectively. E-PhishLLM achieves 87.45\% accuracy, whereas IWSPA-Adv decreases to 67.27\%. LLM-Gen is the most challenging dataset, with only 51.55\% accuracy, despite achieving a phishing recall of 91.90\%. In comparison, the reference datasets achieve substantially higher accuracy, with 94.42\% for Nazario and 98.59\% for Nigerian Fraud.

Few-shot prompting does not consistently improve detection. Accuracy increases slightly for LLM-Gen, from 51.55\% to 54.00\%, and for IWSPA-Adv, from 67.27\% to 71.27\%. In contrast, performance decreases for AI-Based from 98.73\% to 96.82\%, for IWSPA-Syn from 98.04\% to 96.74\%, and particularly for E-PhishLLM from 87.45\% to 77.85\%. The reference datasets remain highly detectable in the few-shot setting, reaching 92.69\% accuracy for Nazario and 99.08\% for Nigerian Fraud.

\begin{figure*}
    \centering
    \begin{minipage}[b]{0.49\textwidth}
        \centering
       \includegraphics[scale=0.47]{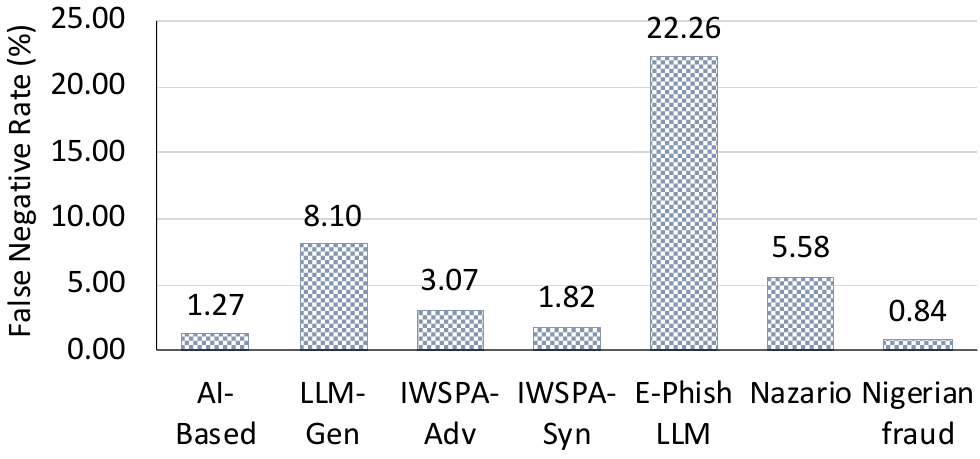}
        \\\small (a) Zero-shot
        \label{fig:Eva_zero}
    \end{minipage}
    \hfill
    \begin{minipage}[b]{0.49\textwidth}
        \centering
        \includegraphics[scale=0.47]{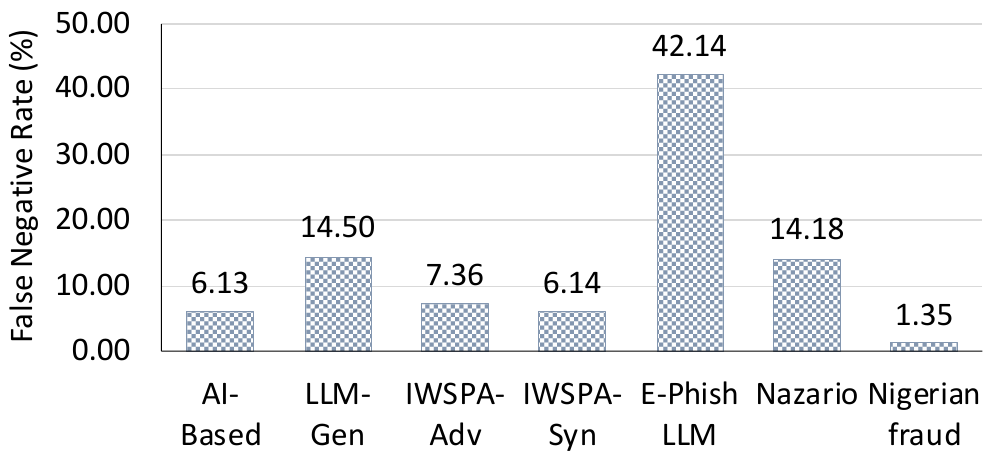}
        \\\small (b) Few-shot
        \label{fig:Eva_few}
    \end{minipage}
    \caption{Evasion capability of phishing emails against LLM in (a) zero-shot and (b) few-shot settings}
    \label{fig:Eva_LLM}   
\end{figure*}

Figure~\ref{fig:Eva_LLM} presents the evasion rates of phishing emails against the LLM. Under zero-shot prompting, E-PhishLLM achieves the highest FNR at 22.26\%, followed by LLM-Gen at 8.10\%. AI-Based has an FNR of only 1.27\%, while IWSPA-Adv and IWSPA-Syn reach 3.07\% and 1.82\%, respectively. The two reference datasets also show low evasion rates, with FNRs of 5.58\% for Nazario and 0.84\% for Nigerian Fraud. However, few-shot prompting substantially changes the evasion pattern. Under few-shot prompting, E-PhishLLM becomes considerably more evasive, with its FNR increasing from 22.26\% to 42.14\%. The FNR also increases to 6.13\% for AI-Based and 14.50\% for LLM-Gen, while IWSPA-Adv and IWSPA-Syn reach 7.36\% and 6.14\%, respectively. Among the two reference datasets, Nazario shows a relatively higher FNR of 14.18\%, whereas Nigerian Fraud displays limited evasion, with an FNR of only 1.35\%.



The results show that the evasion capability of AI-generated phishing emails depends strongly on the detection setting. When ML models and SLMs are trained directly on the evaluated datasets, evasion remains limited, with FNRs generally close to zero. However, substantially higher evasion rates occur when existing phishing-specific SLMs are applied without additional fine-tuning and when an LLM is used directly for classification. In these settings, several AI-generated datasets are more evasive than the two reference datasets. LLM-Gen is particularly challenging for the pre-fine-tuned SLMs, whereas E-PhishLLM shows the highest evasion against the LLM. These findings indicate that AI-generated phishing emails are not inherently difficult to detect when their characteristics are represented during training, but they can pose a substantial challenge to detectors applied to previously unseen generation patterns.

Based on the above findings, we formulate the answer to RQ3 as follows.
\vspace{0.15cm}

\begin{mdframed}[style=RqAnswerFrame]
\textbf{Ans. to RQ3:} 
AI-generated phishing emails show highly dataset- and detector-dependent evasion capability. When ML and SLM detectors are trained on the evaluated datasets, evasion remains very low. In contrast, substantially higher evasion occurs when pre-fine-tuned SLMs and prompting-based LLMs are applied to unseen datasets. This indicates that AI-generated phishing emails can bypass detectors that have not been exposed to their linguistic characteristics.
\end{mdframed}

\section{Synthesis and Implications}\label{sec:discussion}
In this section, we synthesize the findings across the three research questions to develop an \emph{integrated} understanding of AI-generated phishing. We examine how structural and linguistic quality, psychological manipulation, as well as evasion capability relate to each other and what they \emph{collectively} reveal about AI-generated phishing datasets. We then discuss their implications for dataset design, detector robustness, and phishing defense.

\subsection{Insights into AI-Generated Phishing}
Across all three research questions, the evaluated datasets differ substantially in their linguistic characteristics, manipulation strategies, and ability to evade phishing detectors. This variation is important because it suggests that conclusions drawn from one AI-generated phishing dataset may not generalize to others. The generation model, generation objective, and any subsequent adversarial modification appear to shape the resulting phishing characteristics in different ways. 

\subsubsection{Linguistic Variation and Phishing Realism}
The structural and linguistic analysis in Section~\ref{sec:q1_result} shows that AI-generated phishing emails do not simply replicate human-authored phishing messages. Their consistently low BERTScore and BLEU values indicate limited semantic and phrase-level similarity to the reference datasets, while the moderate ROUGE scores suggest that they still retain common phishing-related vocabulary and textual patterns. In addition, relatively low perplexity values indicate more natural and predictable language, while high topic coherence and stability scores suggest well-structured thematic patterns. The number of identified topics further reflects the breadth of thematic coverage. Overall, these results show that low similarity to existing phishing datasets does not automatically imply poor linguistic quality.

This distinction is important for phishing research. Traditional phishing datasets often contain recurring vocabulary, templates, and attack narratives. AI-generated phishing may preserve recognizable elements of phishing communication without reproducing the exact wording found in historical datasets. Therefore, a dataset may differ substantially at the lexical level while still preserving familiar phishing intentions through different linguistic expressions.

\subsubsection{Manipulation Beyond Linguistic Similarity}
A notable pattern becomes apparent when the linguistic analysis in Section~\ref{sec:q1_result} and the psychological analysis in Section~\ref{sec:q2_result} are considered together. Although AI-generated phishing emails differ from the reference datasets in wording and semantic similarity, they still reproduce many of the established psychological manipulation strategies that characterize human-authored phishing. Across the datasets, \textit{Authority} and \textit{Visceral} persuasion dominate, while \textit{Direct Call-to-Action}, \textit{Urgency}, \textit{Threat}, and \textit{Authority Claim} are among the most frequently observed action-oriented strategies. The AI-generated emails also employ multiple forms of impersonation involving authority figures, brands, and services. This suggests that, although the wording of AI-generated phishing differs from that of human-authored phishing, the underlying social-engineering mechanisms remain familiar.

This creates an important distinction between linguistic similarity and functional similarity. A synthetic phishing email does not need to closely resemble an existing phishing email at the lexical or semantic level to reproduce the same persuasive objective. For example, an email can use entirely different wording while still invoking authority, creating urgency, impersonating a trusted entity, and directing the recipient toward an immediate action. Our findings therefore suggest that similarity to historical phishing text alone may not adequately characterize the realism or potential effectiveness of AI-generated phishing. Psychological and behavioral characteristics provide an additional dimension that should be considered when evaluating synthetic phishing datasets.



\subsubsection{Detection Generalization and Evasion}
The evasion evaluation in Section~\ref{sec:q3_result} provides perhaps the clearest practical implication of the distinction between linguistic similarity and functional similarity. When ML and SLM detectors are trained directly on the evaluated datasets, AI-generated phishing emails show very little evasion, with generally negligible FNRs.  
This suggests that their characteristics can be learned when representative examples are available during training. However, the situation changes substantially when existing phishing-specific detectors are applied to unseen datasets. Pre-fine-tuned SLMs show considerably higher FNRs, particularly for LLM-Gen, IWSPA-Adv, and E-PhishLLM.

This contrast suggests that the main challenge posed by AI-generated phishing may be less about inherent detectability and more about distributional generalization. Detectors can perform extremely well when the characteristics of the target phishing distribution are represented in the training data, but their performance can degrade when linguistic patterns or generation characteristics differ from those seen during training. This is especially relevant for generative AI, where new models, prompting strategies, and generation pipelines can introduce previously unseen patterns of phishing content.


The LLM-based evaluation further shows that providing examples to an LLM does not necessarily improve phishing detection across all data distributions. Compared with zero-shot prompting, few-shot prompting improves detection for the two reference datasets but increases evasion for all five AI-generated datasets. 
One possible explanation is that the examples influence the model toward the linguistic and behavioral characteristics represented in those examples. When the input phishing emails differ from these characteristics, the additional context may narrow rather than broaden the model's decision criteria. These results suggest that few-shot prompting should not be assumed to improve phishing detection simply because labeled examples are provided.


Considering the results across the three RQs, we do not observe a simple relationship in which higher linguistic quality produces greater evasion. For instance, E-PhishLLM shows one of the most balanced linguistic profiles and is also the most evasive dataset against the prompting-based LLM detector. However, LLM-Gen, which demonstrates different linguistic and thematic characteristics, is the most evasive against the two pre-fine-tuned SLMs. Conversely, IWSPA-Adv has the weakest overall linguistic profile in our quality analysis, yet still displays greater evasion against several detectors.

These observations suggest that detector evasion is determined by the interaction between the characteristics of a phishing dataset and the representations learned or used by a particular detector, rather than by linguistic fluency or quality alone. A phishing email does not need to be the most fluent, semantically similar, or thematically coherent to exploit a detector's blind spots. Similarly, a linguistically strong phishing dataset is not always difficult to detect when its characteristics are represented during training.
This result cautions against using linguistic quality as a proxy for security risk. Quality assessment and evasion assessment capture different properties and should therefore be considered complementary. 

\subsection{Implications}
The findings of this study have implications for the design of AI-generated phishing datasets, the evaluation of phishing detection systems, and the development of user-based and model-centered defenses.

\subsubsection{Dataset Design and Benchmarking}
AI-generated phishing datasets should not be treated as interchangeable. The evaluated datasets differ substantially in structural and linguistic quality, psychological manipulation patterns, and evasion capability. These differences suggest that the generation process influences not only the wording of phishing emails, but also the social-engineering characteristics represented in the resulting data. The prevalence of persuasion principles, call-to-action strategies, and impersonation techniques varies across datasets, and no single dataset is consistently strongest across all evaluated dimensions.

For dataset developers, these findings have direct implications for benchmark construction. Realistic or fluent generation alone is not sufficient to establish that a dataset provides a challenging security benchmark. Conversely, a dataset with weaker linguistic quality may still be valuable for robustness evaluation if it exposes systematic failure modes in phishing detectors. Moreover, a benchmark based on a single generation model, prompt design, or generation procedure may capture only a limited portion of the broader AI-generated phishing space.

Future datasets should incorporate phishing emails produced using multiple models, prompting strategies, generation procedures, and manipulation profiles. Such diversity can provide broader coverage of AI-generated phishing and reduce dependence on the characteristics of a single source. AI-generated phishing datasets can also serve a broader role than training-data augmentation. Because different datasets expose different weaknesses across detector families, they can be used as stress-test resources for assessing detector generalization and identifying blind spots. Therefore, multi-source synthetic datasets may support both model development and robustness evaluation as phishing generation techniques continue to evolve.

\subsubsection{Detector Robustness and Evaluation}
The contrast between in-dataset and external evaluation highlights an important methodological concern. When ML and SLM detectors are trained directly on the evaluated datasets, evasion remains very low. However, substantially higher evasion occurs when existing phishing-specific detectors are applied to unseen datasets. This suggests that strong performance under random train--test splits within a single dataset may overestimate detector robustness.

Phishing detection studies should therefore evaluate models beyond in-dataset performance. Cross-dataset evaluation, and where appropriate leave-one-source-out evaluation, can provide a more realistic assessment of whether a detector generalizes to phishing generated by models or procedures that were not represented during training. Such evaluation is particularly important when robustness against AI-generated or emerging phishing attacks is claimed.

The findings also show that linguistic quality and evasion capability capture different properties. A phishing dataset with relatively strong linguistic quality is not necessarily difficult to detect when its characteristics are represented in the training data. Conversely, a dataset with weaker linguistic quality may still challenge external detectors. Linguistic quality should therefore not be treated as a direct proxy for detector evasion or security risk.

The psychological analysis further suggests that behavioral and intent-based indicators may provide useful complementary signals for phishing detection. Although AI-generated phishing emails can differ from historical phishing at the lexical level, they continue to rely on familiar strategies such as authority, urgency, threats, direct calls to action, and impersonation. Detection approaches that combine linguistic representations with such behavioral indicators may therefore be less dependent on recurring lexical patterns and potentially more robust to changes in wording.

\subsubsection{Defense Design and User Training}
The similarity in manipulation mechanisms between AI-generated and human-authored phishing has important implications for user-centered defenses. Existing awareness and training programs that teach users to recognize urgency, authority pressure, threats, suspicious requests, and impersonation remain relevant in the generative-AI setting. However, training that relies heavily on familiar wording, fixed templates, or previously seen examples may become less effective when AI-generated phishing expresses the same manipulation strategies through different linguistic formulations.

The LLM-based detection results also indicate that prompt and demonstration design requires careful consideration. Few-shot prompting does not consistently improve phishing detection across different data distributions. In our evaluation, the same few-shot examples reduce evasion for the reference datasets but increase evasion for all five AI-generated datasets. This suggests that additional examples do not automatically improve robustness. Their effectiveness may depend on how well the selected examples represent the characteristics of the phishing emails under evaluation.

Future LLM-based defenses should therefore evaluate multiple prompting configurations and diverse phishing source. More representative demonstrations, examples drawn from multiple phishing-generation families, or dynamically retrieved examples may provide broader coverage. Prompt designs that combine demonstrations with explicit behavioral or intent-based phishing indicators may also help reduce dependence on the linguistic characteristics of a small example set.

Overall, these implications emphasize the need to evaluate AI-generated phishing from multiple perspectives. Dataset quality, manipulation behavior, and evasion capability capture complementary properties. Robust phishing defenses will therefore require diverse datasets, evaluation protocols that test generalization, and training or detection strategies that account for variation across linguistic, behavioral, and generation characteristics.

\section{Threats to Validity}\label{sec:threats}
In this section, we discuss the limitations of this work that might challenge the validity of the results and our efforts for minimizing those threats to validity. 
\subsection{Construct Validity}
The structural and linguistic quality of phishing emails cannot be fully represented by automated text metrics. In our study, the selected metrics capture different aspects of quality. BERTScore, BLEU, and ROUGE measure semantic or lexical similarity to human-authored phishing emails, while Self-BLEU, perplexity, and topic-based measures capture diversity, linguistic predictability, and thematic consistency. These metrics should therefore not be viewed as direct measures of whether an email appears realistic or would successfully deceive a recipient. To reduce reliance on any single metric, we use both reference-based and reference-free measures and interpret their results together.

The reference-based evaluation also depends on the selected two human-authored phishing datasets. We use the Nazario and Nigerian Fraud datasets as reference datasets because they contain human-authored phishing emails from different periods and phishing styles. However, these datasets do not capture the full range of evolving phishing attacks. In addition, dataset-specific characteristics may affect similarity-based scores. For example, the Nigerian Fraud dataset contains many recurring advance-fee fraud messages with similar themes and expressions. We reduce this dependence by also using reference-free measures that do not rely on the reference datasets.

The topic-modeling results may also vary with model configuration and clustering decisions. To reduce this threat, we evaluate topic stability across five runs with different random seeds and report coherence, diversity, stability, and the number of identified topics. Even with this procedure, alternative topic-modeling methods or parameter settings may produce somewhat different topic structures.

The psychological manipulation analysis involves similar construct-related limitations. We assign one dominant persuasion principle to each email, although a phishing email may contain more than one persuasion mechanism. This choice provides a consistent basis for comparison across datasets, but it may simplify the persuasive structure of some emails. We partly address this limitation by allowing multiple call-to-action strategies to be identified in the same email and by analyzing impersonation techniques separately.

Finally, the predefined persuasion, call-to-action, and impersonation categories may not cover every manipulation strategy that can appear in phishing emails. These categories were derived from recurring cues reported in prior phishing and social-engineering research~\cite{champa2025catch, champa2025trick, steves2020categorizing, parsons2019predicting, montanez2020human, ferreira2019persuasion}. We also include an \textit{UNKNOWN} category for impersonation cases that cannot be clearly assigned to the predefined entity types. Therefore, our findings should be interpreted within the scope of the adopted taxonomy rather than as an exhaustive characterization of all possible phishing manipulation strategies.

\subsection{Internal Validity}
The psychological manipulation analysis relies on annotations generated by GPT-4.1-mini. As with any LLM-based annotation process, the generated labels may contain classification errors or reflect model-specific biases. To assess this risk, two authors independently annotate representative samples from all seven datasets. The sample sizes are determined using a 95\% confidence level and a $\pm$10\% margin of error, and inter-rater agreement is measured using Cohen's $\kappa$. This manual validation provides evidence for the reliability of the generated annotations. However, because the complete datasets are not manually labeled, some annotation errors may still remain.

The dataset-specific ML and SLM experiments may also capture stylistic or generation-specific patterns that are unique to individual datasets. As a result, performance measured within the same dataset may be higher than what is observed on previously unseen phishing data. Therefore, we do not interpret the near-perfect within-dataset results as evidence of general detection capability. To examine this issue, we also evaluate pre-fine-tuned phishing detectors by treating each dataset as an external test set. In addition, the LLM-based detector is evaluated without any parameter updates. These settings provide a complementary view of evasion when the detector has not been trained directly on the evaluated dataset.

For the fine-tuned SLMs, input sequences are truncated to a maximum of 256 tokens. Consequently, content appearing beyond this limit is not considered during classification. This may affect longer emails when important phishing cues appear later in the message. We apply the same maximum sequence length across models and datasets to maintain a consistent evaluation setting. However, models with longer context windows may produce different results.

The LLM-based detection results may also depend on prompt design and the examples used in the few-shot setting. We use the same classification prompt across all datasets and provide a balanced set of three phishing and three legitimate examples. This keeps the evaluation setting consistent across datasets. However, different prompt formulations, demonstration examples, or example ordering may lead to different predictions. Therefore, the reported results reflect the prompting configurations evaluated in this study rather than the full range of performance that may be obtained from the LLM.

\subsection{External Validity}
Our study evaluates five publicly available AI-generated phishing datasets. These datasets cover different generation settings, such as multiple generative models and adversarial transformations. However, they do not represent all LLMs, prompting strategies, languages, personalization methods, or future generation techniques. The findings should therefore not be generalized to all AI-generated phishing emails. Instead, our conclusions characterize the evaluated datasets and highlight patterns observed across different generation settings.

The two human-authored reference datasets also do not represent the full range of contemporary phishing. The Nazario and Nigerian Fraud datasets contain phishing emails collected across different time periods and attack styles, but phishing strategies continue to evolve. Modern campaigns may involve cloud services, social platforms, and highly personalized content that are not fully represented in these datasets. Therefore, comparisons with these datasets should be interpreted relative to the selected human-authored phishing references rather than to all contemporary phishing campaigns.

Our study also focuses specifically on email-based phishing. Other phishing channels, such as SMS, voice calls, social media, QR codes, and malicious webpages, may use different forms of manipulation and may present different challenges for detection. Thus, the findings do not directly extend to phishing attacks delivered through other communication channels.

Finally, the evaluated ML, SLM, and LLM models represent only a subset of available phishing detection approaches. Other model architectures, commercial security products, larger language models, or detectors trained on different or more recent data may show different evasion behavior. To reduce this threat, we evaluate detectors with different learning mechanisms and consider both dataset-specific and external evaluation settings. Nevertheless, our findings are limited to the detection models and experimental settings considered in this study.

\subsection{Conclusion Validity}
The datasets used in this study differ substantially in size and class composition. Some datasets contain only phishing emails, while others include both phishing and legitimate samples. As a result, raw annotation counts are not directly comparable across datasets as measures of prevalence. To account for this difference, we interpret the distributions relative to the size and composition of each dataset and focus on recurring patterns rather than absolute counts alone. For the detection experiments, performance metrics are reported separately for each dataset instead of combining datasets with different sizes and class distributions.

The relatively small size of IWSPA-Adv may also make its quality and detection estimates less stable than those obtained from the larger datasets. Therefore, we interpret results involving IWSPA-Adv with caution and place greater emphasis on patterns that are consistent across multiple datasets rather than on isolated numerical differences.

\subsection{Reliability}
To ensure reliability, we follow a consistent and transparent evaluation procedure across all datasets and model settings. The same quality metrics, psychological annotation procedure, and detection protocols are applied throughout the study. Fixed model configurations are used for the ML and SLM experiments, and the same zero-shot and few-shot prompting settings are applied across all datasets in the LLM evaluation. Random seeds are fixed where applicable to reduce variation across runs. To support reproducibility, we release a replication package~\cite{replicationPackageAIPhish} containing the seven datasets, analysis scripts, model configurations, prompts, and evaluation code used in this study. This package enables other researchers to replicate, verify, and extend our findings.

\section{Related Work}\label{sec:related}
Phishing has evolved from manually crafted deceptive messages to increasingly automated and AI-assisted attacks~\cite{roy2024chatbots, eze2024analysis, opara2025evaluating, greco2024david}. Recent advances in LLMs have made it easier to generate fluent, adaptable, and personalized phishing content in large quantities~\cite{heiding2024devising, heiding2025evaluating, pajola2025phishgen}. Prior studies have also used LLMs to generate synthetic or adversarial phishing emails for security research and detector evaluation~\cite{greco2024david, qi2025spearbot}. At the same time, evaluating such datasets requires attention to their linguistic characteristics as well as to the psychological manipulation strategies reflected in the emails and their ability to evade phishing detection systems. In this section, we review prior work in these areas and position our study within the broader literature on AI-generated phishing, psychological manipulation, and automated phishing detection. 

\begin{table*}[htbp]
\centering
\vspace{0.1cm}
\caption{Comparison of related studies on AI-generated phishing emails}
\label{tab:rw}
\setlength\tabcolsep{1.5pt}
\small
\begin{tabular}{|p{1.4cm}|p{2.25cm}|p{2.75cm}|p{2.25cm}|p{2.5cm}|p{5.25cm}|}
\hline
\textbf{Study} &\textbf{Dataset \newline evaluation}& \textbf{Quality \newline analysis} & \textbf{Psychological \newline manipulation \newline adoption} & \textbf{Detection \newline evasion \newline evaluation} &\textbf{Primary difference} \\\hline 

Chen et al.~\cite{chen2025sok} &Reviewed phishing generation and detection methods&stylistic and language characteristics comparison&Persuasion-strategy&Five academic and five industrial phishing detectors&Does not provide metric-based quality assessment, call to action strategies or impersonation analysis\\ \hline 
Qi et al.~\cite{qi2025spearbot}&SpearBot&Human readability assessment&Indirectly (10 attack strategies)&ML, pretrained LM, and LLM&Single generated corpus; no explicit manipulation analysis across datasets\\ \hline
Eze and Shamir~\cite{eze2024analysis}&AI-based dataset&Descriptive and stylometric analysis&No analysis&Conventional ML&No modern quality-metric suite, psychological analysis, or multi-family evasion evaluation\\ \hline
Heiding et al.~\cite{heiding2024devising} &GPT-4-generated phishing dataset&Human deception and effectiveness assessment&V-Triad persuasion framework&LLM-based detection and human judgment&Focuses on generation approach and user effectiveness rather than multi-dataset evaluation\\ \hline
Roy et al.~\cite{roy2024chatbots}&Phishing content generated using ChatGPT, Google Bard, and Claude&No analysis&No analysis&Primarily one prompt-detection approach&Focuses on phishing generation and prevention at the prompt stage rather than post-generation dataset quality, manipulation, and detector-evasion analysis\\ \hline
Opara et al.~\cite{opara2025evaluating}&GPT-4o-generated phishing dataset&Stylometric feature analysis&No analysis&Commercial filters (Gmail, Outlook, and Yahoo) and ML&No multi-dataset manipulation or broad quality analysis\\ \hline
Al-Ajlan et al.~\cite{al2026enhancing}&DeepSeek generated dataset&BERTScore, Self-BLEU, \& perplexity&No analysis&DistilBERT&One detector family and no manipulation or broad evasion analysis\\ \hline
Afane et al.~\cite{afane2024next}&Emails rephrased using LLMs&No analysis&No analysis&Commercial filters, ML, and LLM&Focuses primarily on evasion through LLM-based rephrasing rather than evaluating quality and manipulation\\ \hline
Pajola et al.~\cite{pajola2025phishgen} &E-PhishLLM&Human quality assessment&No analysis&ML and LLM&No broad metric suite or explicit manipulation analysis\\ \hline
Fairbanks and Serra~\cite{fairbanks2024generating}&Emails rewritten using AI &No analysis&No analysis&NLP and LLM&Focuses on adversarial rewriting; no quality or persuasion analysis\\ \hline
Gutierrez et al.~\cite{gutierrez2026cross}&GPT, DeepSeek, Llama generated phishing&Stylometric analysis&No analysis&ML& No semantic or manipulation analysis\\ \hline
Kulal et al.~\cite{kulal2025robust}&LLM-generated and adversarial phishing emails&Limited (examines preprocessing/text characteristics)&No analysis&ML&Focuses on ML robustness and preprocessing effects rather than broad linguistic-quality assessment, psychological manipulation, and evasion\\ \hline
Greco et al.~\cite{greco2024david}&WormGPT-generated phishing&Stylometric feature analysis&Persuasion used in generation&ML&Detects AI authorship, not phishing evasion\\ \hline
\textbf{Our study}&Five AI-generated and two human-authored reference datasets&BERTScore, BLEU, ROUGE, Self-BLEU, perplexity, and topic analysis &Persuasion principles, call to action strategies and impersonation techniques&Across traditional ML, SLMs, and LLM with zero-shot and few-shot prompting&Multi-dataset evaluation of linguistic quality, psychological manipulation, and evasion across multiple detector families\\ \hline

\end{tabular}
\end{table*}

Table~\ref{tab:rw} provides a comparative overview of prior studies related to AI-generated phishing emails. Table~\ref{tab:rw} provides a comparative overview of prior studies related to AI-generated phishing emails. For each study, it summarizes the dataset evaluation, quality assessment, psychological manipulation analysis, and phishing detection or evasion evaluation, along with the primary difference from this study.
Among these studies, Chen et al.~\cite{chen2025sok} reviewed prior work on phishing generation as well as detection and also evaluated several phishing detectors. Their study compared human-written and LLM-generated phishing emails and examined linguistic characteristics, persuasion strategies, and detection performance. They found that LLM-generated phishing can differ from human-written phishing in both language and persuasion patterns, and that detection performance can vary across generation methods and LLMs. In contrast, our study focuses on publicly available AI-generated phishing datasets. We compare these datasets based on structural and linguistic quality, psychological manipulation strategies, and evasion capability across ML, SLM, and LLM-based detectors.

Qi et al.~\cite{qi2025spearbot} proposed Spearbot, a generative-critique framework for producing spear-phishing emails using LLM-based generation, jailbreak prompting, and multi-LLM critique. They generated 1,000 spear-phishing emails and evaluated them from both human and automated defense perspectives, including readability, deception, and detection by ML models, pretrained language models, and LLM. The generated emails achieved high bypass rates across multiple detector classes, while augmenting detector training with SpearBot samples improved robustness. In contrast to our study, their work focuses on a single dataset rather than systematically comparing multiple publicly available AI-generated phishing datasets. It also does not explicitly characterize persuasion principles, call-to-action strategies, or impersonation techniques across datasets.

Eze and Shamir~\cite{eze2024analysis} developed a dataset of AI-generated phishing emails and evaluated ML approaches for identifying phishing and distinguishing AI-generated phishing from human-written phishing. Their study showed that classical ML models can identify many AI-generated phishing emails, but detection is not perfect. Their work mainly focuses on dataset creation and ML-based classification. Our work differs by examining this dataset as one of several publicly available AI-generated phishing datasets and compares them using reference-based along with reference-free linguistic quality measures, psychological manipulation analysis, as well as evasion evaluation across ML, transformer-based SLM, and LLM-based detectors.

Heiding et al.~\cite{heiding2024devising} studied how large language models can be used to generate and detect phishing emails. They compared GPT-4-generated phishing emails with emails created using the human-designed V-Triad persuasion approach. Their user study showed that the V-Triad emails achieved higher click-through rates than the GPT-4-generated emails. They also evaluated several LLMs for phishing detection and compared their performance with human judgments. In contrast to our study, their work focuses on comparing different phishing construction approaches and measuring their effectiveness through a user study rather than systematically evaluating multiple publicly available AI-generated phishing datasets. It also does not conduct dataset-level linguistic quality analysis or systematically characterize persuasion principles, call-to-action strategies, and impersonation techniques across datasets.

Roy et al.~\cite{roy2024chatbots} investigated the use of commercial LLMs, including ChatGPT, Google Bard, and Claude, for generating phishing content. They showed that these models could be prompted through jailbreak techniques to produce phishing emails and other phishing artifacts. They also proposed a classifier to detect and block phishing-related prompts before the content is generated. Their work mainly focuses on phishing generation and generation-side defense. Our study instead evaluates publicly available AI-generated phishing datasets after generation, focusing on their linguistic quality, manipulation strategies, and ability to evade different phishing detection models.

Opara et al.~\cite{opara2025evaluating} evaluated GPT-4o-generated phishing emails against commercial email filters and also examined their stylometric characteristics. They tested whether the generated emails could bypass Gmail, Outlook, and Yahoo filters and used ML models based on stylometric features to detect AI-generated phishing. Their results showed that many AI-generated phishing emails could bypass some commercial filters, while stylometric features were still useful for detection. Their work focuses on a small set of GPT-4o-generated emails and does not compare multiple AI-generated phishing datasets. In contrast, our study evaluates several publicly available datasets using linguistic quality measures, psychological manipulation analysis, and evasion testing across ML, SLM, and LLM-based detectors.

Al-Ajlan et al.~\cite{al2026enhancing} generated phishing and non-phishing emails using DeepSeek-7B-Chat through both prompt engineering and fine-tuning, and evaluated the generated data using BERTScore, Self-BLEU, and perplexity. Then, they trained DistilBERT classifiers using the original, synthetic, and combined datasets. Their results showed that fine-tuned generation produced slightly stronger semantic similarity and diversity characteristics, while combining original and synthetic data generally improved detection performance. In contrast to our study, their work focuses on a newly generated DeepSeek-based dataset and evaluates its usefulness with a single detector family rather than systematically comparing multiple publicly available AI-generated phishing datasets. It also does not examine psychological manipulation strategies, or evaluate evasion across multiple detector families.

Afane et al.~\cite{afane2024next} studied whether LLM-rephrased phishing emails can bypass existing phishing detectors. They used human-written phishing emails from the Nazario and Nigerian Fraud datasets and rephrased them using LLMs. They then evaluated commercial filters, traditional ML models, and LLM-based detectors on the original and rephrased emails. Their results showed that detection performance decreased for the LLM-rephrased phishing emails. Their work mainly focuses on detector evasion through LLM-based rephrasing. In contrast, our study evaluates multiple publicly available AI-generated phishing datasets and examines not only evasion capability, but also their linguistic quality and psychological manipulation strategies.

Pajola et al.~\cite{pajola2025phishgen} introduced E-PhishGen, a framework for generating phishing emails, and released the E-PhishLLM dataset. They also evaluated several phishing detectors on existing benchmark datasets and on E-PhishLLM. Their results showed that models with very high performance on existing datasets can perform much worse when tested on a different phishing dataset, showing a generalization problem. Their work mainly focuses on creating a new phishing dataset and evaluating detector generalization. In comparison, our study examines E-PhishLLM alongside several other AI-generated phishing datasets using reference-based as we;; as reference-free quality metrics, psychological manipulation analysis, and evasion evaluation across multiple detector families.

Fairbanks and Serra~\cite{fairbanks2024generating} investigated how LLMs can be used to rewrite existing phishing emails to improve their ability to bypass detection systems. They used multiple LLMs with reflection and beam-search-based optimization to transform detectable phishing emails and evaluated the resulting attacks against institutional security tools, NLP-based detectors, and LLM-based detectors. Their results showed that LLM-based rewriting substantially increased bypass success (up to 98\%), while their proposed defensive prompting method improved phishing identification. Their study mainly focuses on adversarial rewriting and operational detector bypass, while we systematically compare multiple publicly available AI-generated phishing datasets. We also evaluate broader linguistic quality and examine the psychological manipulation techniques reflected in AI-generated emails.

Gutierrez et al.~\cite{gutierrez2026cross} examined the transferability of phishing detectors across human-written and LLM-generated phishing emails. They analyzed emails generated by GPT-4.1, DeepSeek 3.2, and Llama 3.3 70B using stylometric features and evaluated detection under intra-model, cross-model, cross-dataset, and pooled-generator settings. Their results showed strong within-generator performance, but performance dropped when models were transferred across different LLM generators, although threshold recalibration recovered much of this loss. However, their work focuses on distinguishing AI-generated phishing from human-written phishing rather than evaluating whether AI-generated phishing can evade phishing-versus-legitimate detectors. In contrast to our study, it also does not assess semantic and lexical similarity, thematic characteristics, or psychological manipulation strategies.

Kulal et al.~\cite{kulal2025robust} evaluated ML-based phishing detectors against conventional, LLM-generated, and adversarial phishing emails. They showed that detection performance can vary across phishing types and that preprocessing choices affect robustness to LLM-generated and adversarial emails. Their work focuses mainly on improving ML-based detection robustness. In this study, we evaluate multiple publicly available AI-generated phishing datasets and examine their linguistic quality, psychological manipulation strategies, and evasion capability across ML, SLM, and LLM-based detectors.

Greco et al.~\cite{greco2024david} compared human-written phishing emails with WormGPT-generated phishing emails. They generated phishing emails using different topics and persuasion principles and evaluated several ML models to distinguish human-written from LLM-generated phishing. Their results showed that the two types of phishing emails can be separated with high accuracy using text-based features. Their work focuses mainly on identifying LLM-generated phishing and uses persuasion principles as part of the generation process. In contrast, our study compares multiple publicly available AI-generated phishing datasets and examines their linguistic quality, psychological manipulation strategies, and ability to evade phishing detectors.

Overall, prior studies show that LLMs can generate convincing phishing emails and that these emails can challenge existing detection systems. However, most studies focus on a single generated dataset, a specific generation method, or one aspect of evaluation. A systematic comparison of multiple publicly available AI-generated phishing datasets across linguistic quality, psychological manipulation, and evasion capability remains limited. Our study addresses this gap by examining these three aspects across multiple datasets and detector families. We also use two human-authored phishing datasets as references for comparison.

\section{Conclusion}\label{sec:conclusion}
In this study, we empirically evaluate five AI-generated phishing datasets to assess their structural and linguistic quality, psychological manipulation, and evasion capability. We use the human-authored Nazario and Nigerian Fraud datasets as references for comparison. Using both reference-based and reference-free metrics, we find that AI-generated phishing emails differ considerably from human-authored phishing in semantic and phrase-level similarity. Among the evaluated datasets, E-PhishLLM shows relatively stronger semantic similarity, low perplexity, moderate internal diversity, and stable thematic structure, while IWSPA-Syn also demonstrates strong thematic quality and diversity.

Then, we use GPT-4.1-mini to analyze the psychological manipulation reflected in AI-generated phishing emails and find that they preserve established social-engineering behavior. Authority and Visceral persuasion are prominent across the datasets, while Social persuasion is the least prevalent. Direct calls to action, urgency, threats, and authority claims are also frequently used to prompt recipients to take action, while multiple forms of impersonation are widely represented. However, the prevalence and combination of these manipulation tactics remain highly dataset-dependent.

To assess the evasion capability of phishing emails, we evaluate their performance across three ML models, two transformer-based SLM settings (fine-tuned and pre-fine-tuned), and LLMs under zero-shot and few-shot settings. The results show that AI-generated phishing is not inherently difficult to detect when representative examples are available during training. However, evasion increases substantially when phishing specific SLMs and LLMs are applied to unseen data. This indicates that detector robustness depends strongly on generalization to previously unseen generation patterns.

Overall, our findings show that AI-generated phishing datasets vary considerably in quality, manipulation strategies, and evasion capability. In future work, we plan to address the limitations identified in Section~\ref{sec:threats}. We plan to investigate additional features and evaluation settings to improve the robustness of phishing detection against AI-generated phishing emails. The findings of this study emphasize that future phishing benchmarks should incorporate diverse generation models, prompting strategies, and manipulation profiles. Phishing detector evaluations should extend beyond conventional in-dataset testing to assess cross-dataset generalization.


\bmhead{Author Contributions}
All authors reviewed the manuscript. A.I.C. contributed to the study conception and design, data acquisition, experimental implementation, data analysis and interpretation, data visualization, manuscript organization, and drafting of the manuscript. M.F.R. contributed to the study conception, literature review, manual validation, manuscript organization, and manuscript editing. M.F.Z. contributed to the study conception, manuscript organization and visualization, critical revision of the manuscript, project supervision and management, provision of resources and approval of the version submitted for publication.

\bmhead{Funding}
This study received no funding from any funding agency.

\bmhead{Data Availability}
To ensure reproducibility and support open science, we release a replication package for this study on figshare~\cite{replicationPackageAIPhish}. It is currently accessible to anyone with the private link provided for review. We will make the package publicly available upon acceptance and update the manuscript with its public DOI and link.

\section*{Declarations}
\bmhead{Competing interests}
The authors declare no competing financial and/or non-financial interests.

\bmhead{Ethics approval and consent} 
Not applicable. This study does not involve human participants, animals, or the collection of personal data.


\balance
\bibliographystyle{spmpsci} 
\bibliography{phishing-long, URL_ref, my_pub_ref}

\end{document}